\documentclass[11pt,a4paper]{article}
\usepackage{preprint}

\graphicspath{{figures/}}

\title{\textbf{Toward Default Mode Network Connectivity-Guided\\
Frequency Selection for taVNS in\\
Major Depressive Disorder}}

\author{%
  \parbox{\dimexpr\textwidth-2\tabcolsep\relax}{\centering\normalsize
    Sarah Alizadeh$^{1,2,3,\ast}$,
    Jos\'e C. Garc\'ia Alanis$^{1,2,4,\ast}$,
    Svenja Jule Francke$^{1}$,
    Dorian Kock$^{1}$,
    Hamed Nili$^{1}$,
    Clara Nittel$^{3}$,
    Alexander von L\"uhmann$^{5,6}$,
    Ina Kluge$^{1}$,
    Sharmili Edwin Thanarajah$^{7}$,
    Andreas Jansen$^{1,2}$,
    Christoph Mulert$^{2,8}$,
    Benjamin Straube$^{1,2}$,
    Tilo Kircher$^{1,2}$,
    Hamidreza Jamalabadi$^{1,2,9}$,
    Felix P. Bernhard$^{1,\dagger}$}\\[2.4em]
  \parbox{0.95\textwidth}{\small\raggedright
    $^{1}$ Department of Psychiatry and Psychotherapy, Philipps-Universit\"at Marburg, Germany\\
    $^{2}$ Center for Mind, Brain, and Behavior (CMBB), Philipps-Universit\"at Marburg, Germany\\
    $^{3}$ Department of Child and Adolescent Psychiatry, Psychosomatics and Psychotherapy, Philipps-Universit\"at Marburg, Germany\\
    $^{4}$ Department of Psychology, Philipps-Universit\"at Marburg, Germany\\
    $^{5}$ BIFOLD -- Berlin Institute for the Foundations of Learning and Data, Germany\\
    $^{6}$ Technische Universit\"at Berlin, Germany\\
    $^{7}$ Department of Psychiatry, Psychosomatics and Psychotherapy, University Hospital Frankfurt am Main -- Goethe University, Germany\\
    $^{8}$ Department of Psychiatry and Psychotherapy, Justus-Liebig-Universit\"at Gie{\ss}en, Germany\\
    $^{9}$ Faculty of Medicine, University of British Columbia, Canada\\[1.2em]
    \textbf{ORCID:}
    Jos\'e C. Garc\'ia Alanis, \href{https://orcid.org/0000-0003-3459-222X}{0000-0003-3459-222X};
    Hamed Nili, \href{https://orcid.org/0000-0002-6629-7957}{0000-0002-6629-7957};
    Hamidreza Jamalabadi, \href{https://orcid.org/0000-0003-2485-2374}{0000-0003-2485-2374}.}%
}
\date{}

\begin{document}

\maketitle

\begingroup
\renewcommand{\thefootnote}{}
\footnotetext{$^{\ast}$These authors contributed equally as co-first authors.\quad
  $^{\dagger}$Correspondence: \href{mailto:felix.bernhard@staff.uni-marburg.de}{felix.bernhard@staff.uni-marburg.de}}
\addtocounter{footnote}{-1}
\endgroup

\begin{abstract}
\noindent\textbf{Background:} Transcutaneous auricular vagus nerve stimulation (taVNS)
is a promising non-invasive intervention for major depressive
disorder (MDD). However, stimulation frequencies are typically fixed across
patients, despite considerable interindividual heterogeneity.

\noindent\textbf{Objective:} Here, we used functional near-infrared
spectroscopy (fNIRS) to characterize default mode network (DMN) connectivity
across taVNS frequencies, as a step toward brain connectivity-guided
parameter selection.

\noindent\textbf{Methods:} Nineteen adults with mild-to-moderate MDD and 19
healthy controls underwent fNIRS at baseline and during sham and taVNS at 2,
10, 25 and 40 Hz. We compared each participant\textquotesingle s DMN pattern
with a healthy-control template and defined the frequency with the most
healthy-like pattern as the \emph{candidate frequency}.

\noindent\textbf{Results:} Larger baseline deviation from the template was
associated with more severe symptoms ($\rho$ = 0.58, p = 0.011; 95\%
CI [0.09, 0.87]). Furthermore, the candidate frequency differed between
participants (10 Hz: 6 of 19; 2 and 25 Hz: 5 each; 40 Hz: 3), but no
single frequency was favored at the group level. Compared with sham,
the candidate frequency was not closer to the template than expected from
selecting the best of four frequencies (p = 0.81). However,
the same candidate frequency was selected when the first and second halves of
the stimulation blocks were analyzed separately in 12 of 19 MDD participants,
indicating within-session
consistency.

\noindent\textbf{Conclusions:} Our findings indicate that baseline DMN
deviation represents a promising fNIRS marker of symptom severity, and
frequency-specific DMN responses are heterogeneous between participants but consistent within
participants and session. This supports investigating individualized frequency
selection in prospective tests against fixed-frequency and sham stimulation.

\end{abstract}


\maybelinenumbers
\maybetableofcontents

\section{Introduction}
\label{sec:introduction}

Major depressive disorder (MDD) is among the most prevalent and debilitating
mental health conditions worldwide \citep{Marx2023-vl,Yan2024-pr}, leading to
significant burdens on both personal and societal (e.g., economic) levels
\citep{Greenberg2021-lc}. The clinical presentation of MDD varies
substantially among individuals \citep{Malgaroli2021-lm}, spanning cognitive,
affective and broader biological systems \citep{Fried2015-mn,Milaneschi2020-to}.
Treatment response and disease trajectories also vary considerably
\citep{Teutenberg2025-co}. For instance, large clinical
trials indicate that about one third of MDD patients do not show clinically
relevant treatment responses even after several different consecutive
treatment alternatives (e.g., pharmacotherapy, psychotherapy)
\citep{Rush2006-kc}. This heterogeneity highlights the need for
new and adjunctive interventions and efforts to better characterize
acute treatment response indicators so that interventions, and their specific
application parameters, can be selected and evaluated early and tailored to
the individual patient \citep{Williams2017-hr}.

Transcutaneous auricular vagus nerve stimulation (taVNS), for instance, has
emerged as a promising technique for the treatment of MDD
\citep{Parente2024-jf,Sun2026-qr}.
taVNS is a non-invasive neuromodulation technique that involves delivering
electrical pulses typically to the cymba conchae, an area of the external ear,
with the goal of stimulating the auricular branch of the vagus nerve
\citep{Farmer2020-zo,Butt2020-bn}, offering a safe and
cost-effective intervention \citep{Guerriero2021-pm,Tan2023-hn} that, unlike
electroconvulsive therapy or transcranial magnetic stimulation, can be
self-administered at home \citep{Parente2024-jf,Sun2026-qr}.
Research from invasive vagus nerve stimulation (VNS),
which, unlike its non-invasive counterpart, involves surgically implanting
a stimulator that delivers the pulses directly to the
cervical vagus nerve \citep{Austelle2024-au}, indicates that stimulating the
vagus nerve might induce neuromodulatory effects via afferent fibers that reach
the nucleus tractus solitarii and, from there, the locus coeruleus and dorsal
raphe nuclei, whose ascending monoaminergic projections modulate multiple brain
circuits, including distributed cortical regions \citep{Nemeroff2006-aa,
Teckentrup2021-oe,Austelle2024-au}.
Indeed, taVNS has been shown to increase activity in the nucleus tractus
solitarii and the locus coeruleus compared to sham stimulation in healthy
populations \citep{Yakunina2017-gw}, and to modulate functional
connectivity among limbic, reward-related and prefrontal brain regions in MDD
patients, with these changes being associated with clinical improvement
\citep{Parente2024-jf}.

With regard to MDD, a prominent finding is that taVNS influences the
default mode network (DMN): a four-week course of treatment with
taVNS at 20 Hz has been shown to modulate DMN functional
connectivity, with connectivity increases that were associated
with the reduction of depressive symptoms \citep{Fang2016-ou}.
This is of particular relevance because neuroimaging studies have consistently
identified aberrant activity and connectivity in the DMN, a set of medial
prefrontal, posterior medial, inferior parietal, and lateral temporal brain
regions that is most active at rest and during internally directed thought
\citep{Raichle2015-rx,Buckner2008-ng} (e.g., rumination \citep{Zhou2020-rq,
Chou2023-wm}, a hallmark of MDD), as a correlate of MDD
\citep{Chen2022-qz} and, importantly, MDD treatment response
\citep{Korgaonkar2020-er,Long2025-fu}.
Notably, hypo- and hyperconnectivity of the DMN have both been reported in
depression \citep{Kaiser2015-jw,Zhang2025-ag,Tozzi2024-cq},
and it seems likely that this variability reflects the underlying
heterogeneity in the expression of symptoms \citep{Liang2020-gw}.
While aberrant activity and connectivity
patterns in and between other brain areas and networks (e.g., the salience and
frontoparietal control networks) and their interplay with the DMN are
also consistently reported in MDD \citep{Kaiser2015-jw, Zhang2025-ag},
the DMN is the network most consistently tied to the core symptoms of
MDD, and its abnormalities are observed in task-free resting-state recordings
\citep{Zhang2025-ag}, which makes it both a candidate target for
neuromodulation and a readout that can be obtained repeatedly without a task or
paradigm.

The neurophysiological effects of
taVNS are, however, likely to depend on a wide variety of parameters
\citep{Parente2024-jf}, such as stimulation site
\citep{Yakunina2017-gw} and stimulation frequency, i.e., the pulse
repetition rate of the stimulation train in Hz
\citep{Kong2018-kt,Lomarev2002-pq}. Experimental studies in healthy
populations typically employ stimulation frequencies centered around 25 Hz
\citep{Gianlorenco2022-cg}, a setting adopted largely by convention, as
dose-response studies remain scarce \citep{Farmer2020-zo}. These protocols have not
been formally validated for the treatment of depression, and clinical studies
have used a wide range of frequencies (1.5--120 Hz)
\citep{Guerriero2021-pm,Yakunina2017-gw,Kong2018-kt,
Ma2022-lf}, most often a fixed 20 Hz \citep{Sun2026-qr}, without a systematic
comparison within the same patients. In MDD, the imaging evidence for network
effects of taVNS stems from a small number of cohorts stimulated at 20 Hz
\citep{Parente2024-jf,Sun2026-qr}.
That the choice matters is suggested by preclinical and clinical
evidence that different stimulation frequencies preferentially engage
different neurochemical and brainstem responses \citep{Kaniusas2019-xy,
Farmer2020-zo}. For instance, 100 Hz taVNS produces stronger functional
magnetic resonance imaging (fMRI) responses in key brainstem regions, including
the locus coeruleus, than lower stimulation frequencies \citep{Sclocco2020-sd}.
Relatively low frequencies, such as 2--10 Hz, remain under-investigated in
affective disorders, with inconsistent or limited findings in both clinical and
preclinical settings \citep{Gianlorenco2022-cg,
Atanackov2025-up}. In the absence of systematic studies of frequency-specific
taVNS effects in clinical populations, the parameter space itself needs to be
mapped before neuromodulatory interventions for depression can be
individualized and optimized. Moreover, there is currently no consensus on
biomarkers that could guide the choice of stimulation parameters
\citep{Farmer2020-zo}.

While most neuroimaging research on taVNS has relied on
fMRI to assess changes in functional brain network
organization \citep{Fang2016-ou,Sclocco2020-sd}, here we employed
functional near-infrared spectroscopy (fNIRS), a non-invasive optical imaging
technique that measures cortical hemodynamic responses
\citep{Chao2021-gx,Ho2020-ws}. fNIRS is portable, affordable, and
motion-tolerant, and it can be recorded while the stimulation device is in
place, without the safety and compatibility constraints of MRI, at the cost of
not being able to reach deep brain regions \citep{Pinti2020-mx}.
In the present study, we used fNIRS to characterize DMN
functional connectivity patterns in individuals with MDD during sham
stimulation and during taVNS at four frequencies (2 Hz, 10 Hz, 25 Hz, and
40 Hz) within a single session \citep{Francke2026-za}.

We quantified DMN connectivity using the pattern of the six unique pairwise
connections among the four DMN nodes within reach of a DMN-optimized fNIRS
montage and measured its correlation distance (1 $-$ Pearson r) from a
healthy-control baseline reference, a single network-level summary of how
closely each participant\textquotesingle s DMN connectivity configuration
resembles the healthy reference. We postulate that if stimulation at a given
frequency has a favorable effect on a participant, it should move the
participant\textquotesingle s DMN connectivity configuration closer to the
healthy reference. There is reason to believe this because antidepressant
treatment has been shown to normalize aberrant DMN dynamics in MDD patients
\citep{Tian2020-ao}, and a similar reversal of functional connectivity patterns
has been reported after taVNS, in association with clinical changes
\citep{Parente2024-jf}. Our goals were, first, to test whether the deviation of
a participant\textquotesingle s baseline DMN connectivity pattern from this
reference is related to symptom severity, as a check of the clinical relevance
of the measure; second, to describe whether and how DMN connectivity patterns
vary across the four stimulation frequencies and across individuals; and
third, to define, within each participant, the stimulation frequency with the most
healthy-like pattern as a candidate frequency for
prospective testing, and to compare it with sham while accounting for the
selection. Because the healthy and MDD groups completed the same session, we also asked
whether the change from baseline to the final rest differed between patients
and controls.

\section{Materials and Methods}
\label{sec:materials-and-methods}

\subsection{Participants}
\label{sec:participants}

We enrolled 56 subjects in the study: 29 participants with major
depressive disorder (MDD) and 27 healthy controls (HC). MDD participants were
recruited via the in- and outpatient services of the Department of Psychiatry
and Psychotherapy at the Philipps-Universität Marburg. The
sample was intended to cover the mild-to-moderate range
\citep{Zimmerman2013-wj}. For safety and feasibility, patients with severe
depression (HAMD-17 $\geq$ 24), current or recent antidepressant medication
(within two weeks) or suicidal ideation were not eligible.

Healthy controls were recruited as a community sample via local advertisements
and university mailing lists. Recruitment for both groups was done during the
same period and all participants underwent the same screening procedures for
inclusion (see Section~\ref{sec:clinical-assessment}).
Of the 29 subjects recruited through the patient route, one withdrew before
the clinical assessment, two could not be fitted with the fNIRS optode cap,
one was not included because of current antidepressant medication, and two
had a previous but no current depressive episode at the clinical assessment.
Three HC recordings from the initial phase of the study were discarded
because of an incorrect optode setup. Complete fNIRS recordings were thus
available for 23 MDD participants and 24 HC. The recruitment target of about
20 analyzable participants per group had been set on feasibility grounds,
without a formal power calculation. With 20 participants per group, we
estimated that a correlation test at two-sided $\alpha = 0.05$ has about 80\%
power for $|\rho| \geq 0.6$ and a two-sample comparison for $d \geq 0.9$, so we
expected that only large effects would be reliably detectable.

After fNIRS quality control (Section~\ref{sec:fnirs-data-preprocessing};
Supplementary Fig.~\suppfig{1}), four MDD participants (one without a usable
short-separation channel in several blocks, three with insufficient channel
coverage) and five HC participants (insufficient channel coverage) were
excluded, leaving 19 participants per group (MDD: mean age 32.7 years,
SD 8.7, range 21--56, 7 women; HC: 35.9 years, SD 14.2, range 22--63,
7 women). Table~\ref{tab:demographics} summarizes the analyzed sample
(full descriptives in Supplementary Table~\supptab{1});
Supplementary Table~\supptab{2} gives the full recruited sample.

All participants were right-handed and had normal or corrected-to-normal
vision. All participants gave written informed consent and received compensation
according to institutional guidelines. The study was approved by the ethics
committee of the Faculty of Medicine, University of Marburg (23-232 BO), and
conducted in accordance with the Declaration of Helsinki.

\subsection{Clinical Assessment and Eligibility}
\label{sec:clinical-assessment}

The MDD diagnosis was confirmed during a pre-screening appointment with a
semi-structured clinical interview based on the SCID-5-CV
\citep{Beesdo-Baum2019-zs} led by a certified psychiatrist or trained
medical staff. Depressive symptom severity was rated using the Hamilton
Depression Rating Scale \citep{Hamilton1960-lz}. The 24-item form was
administered, but we report the standard 17-item score (HAMD-17, items 1--17)
as the primary severity measure, with the HAMD-24 total reported in the
Supplementary Results for completeness.

In the analyzed MDD group, HAMD-17 scores ranged from 6 to 23 (mild, 8--16:
$n = 13$; moderate, 17--23: $n = 5$).
One participant with a confirmed inclusion diagnosis scored below the mild
range at the study assessment (HAMD-17 = 6) and was retained. Healthy controls
had no current psychiatric disorder and took no antidepressant medication. HAMD-17 scores in the HC sample did not exceed 4. All
participants additionally completed the Beck Depression Inventory-II (BDI-II)
\citep{Beck1996-vy}, the Hamilton Anxiety Rating Scale (HAMA)
\citep{Hamilton1959-jw} and the Pittsburgh Sleep Quality Index (PSQI)
\citep{Buysse1989-ga} for descriptive characterization.

\begin{table}[t]
\centering
\small
\begin{threeparttable}
\caption{Demographic and clinical characteristics of the analyzed sample.}
\label{tab:demographics}
\begin{tabular}{lcccc}
\toprule
& MDD (n = 19) & HC (n = 19) & Statistic & $p$ \\
\midrule
Age, years & 32.7 $\pm$ 8.7 & 35.9 $\pm$ 14.2 & $t(29.9) = -0.83$ & 0.416 \\
Female, n (\%) & 7 (37\%) & 7 (37\%) &  &  \\
HAMD-17 & 13.7 $\pm$ 4.9 & 0.4 $\pm$ 1.0 & $U = 361$ & $<$ 0.001 \\
BDI-II & 27.2 $\pm$ 10.6 & 0.7 $\pm$ 1.2 & $U = 361$ & $<$ 0.001 \\
HAMA & 13.6 $\pm$ 4.9 & 0.3 $\pm$ 0.7 & $U = 361$ & $<$ 0.001 \\
PSQI & 11.1 $\pm$ 3.6 & 2.3 $\pm$ 2.3 & $U = 352$ & $<$ 0.001 \\
\bottomrule
\end{tabular}
\begin{tablenotes}[flushleft]
\footnotesize
\item \textit{Note.} Values are mean $\pm$ SD unless stated otherwise. MDD = major depressive disorder; HC = healthy controls; HAMD-17 = Hamilton Depression Rating Scale, 17-item version (sum of items 1--17 of the 24-item form; HAMD-24 in Supplementary Table S1); BDI-II = Beck Depression Inventory-II; HAMA = Hamilton Anxiety Rating Scale; PSQI = Pittsburgh Sleep Quality Index. Age was compared with Welch's $t$-test and questionnaire scores with two-sided Mann--Whitney $U$ tests.
\end{tablenotes}
\end{threeparttable}
\end{table}

\subsection{taVNS Stimulation and Experimental Paradigm}
\label{sec:tavns-stimulation-and-experimental-paradigm}

The goal of the experiment was to better understand frequency-related
effects of taVNS on DMN connectivity. A step-by-step description of the session
protocol, including cap fitting, electrode placement and the calibration
routine, is published separately \citep{Francke2026-za}. For completeness, we
summarize the essentials here.

\begin{figure}[!tp]
\centering
\begin{subfigure}[t]{0.36\textwidth}
  \caption{}\label{fig:1a}
  \includegraphics[width=\linewidth]{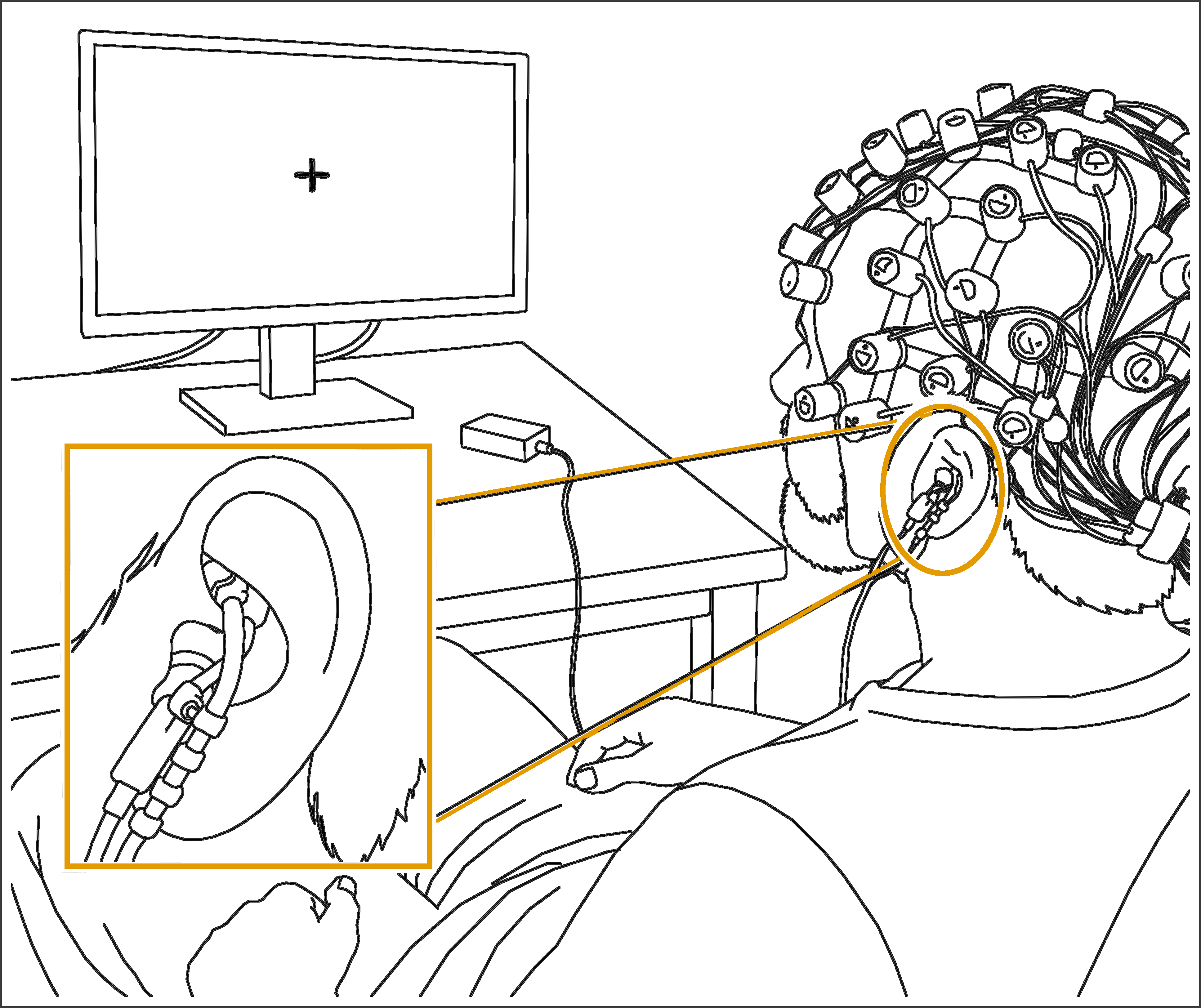}
\end{subfigure}\hfill
\begin{subfigure}[t]{0.62\textwidth}
  \caption{}\label{fig:1b}
  \includegraphics[width=\linewidth]{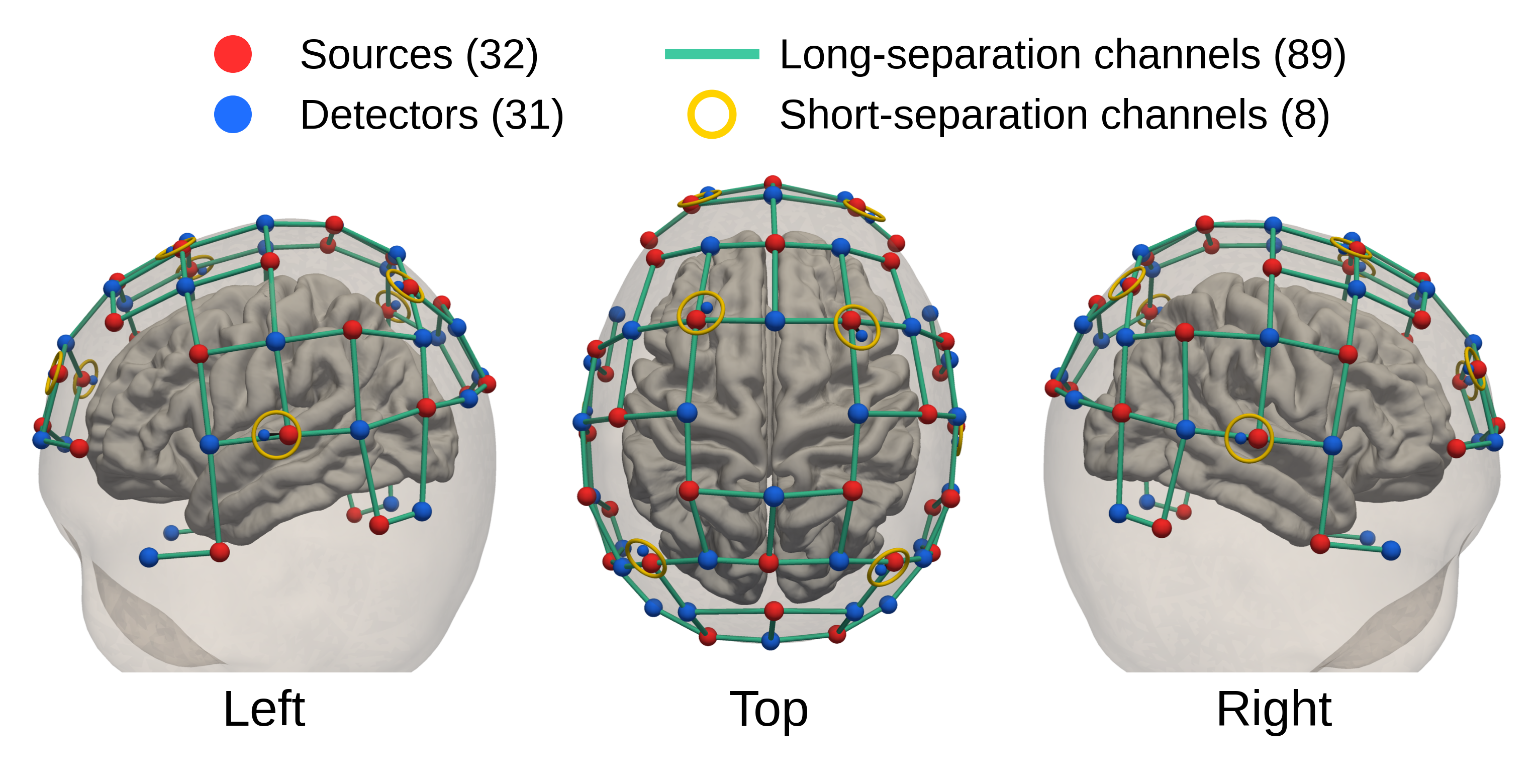}
\end{subfigure}\\[0.8em]
\begin{subfigure}[t]{\textwidth}
  \caption{}\label{fig:1c}
  \includegraphics[width=\linewidth]{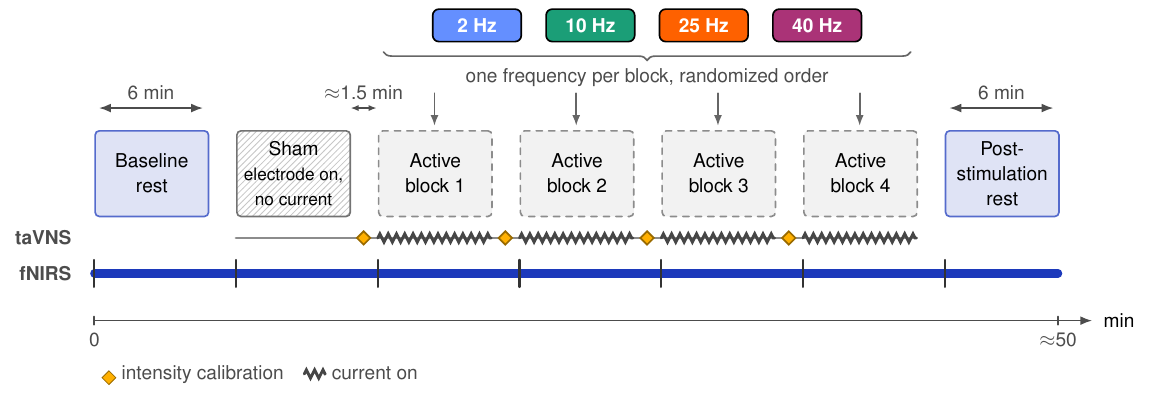}
\end{subfigure}
\caption{\textbf{Study design and fNIRS montage.} (A) Recording setup: the participant sits with the fNIRS cap and fixates a cross on the monitor; the inset shows the taVNS electrode in the cymba conchae of the left ear (schematic drawing based on a photograph of an author). (B) fNIRS montage rendered on a standard head (fsaverage; cortical surface shown through the translucent scalp): 32 sources (red), 31 detectors (blue), 89 long-separation channels (teal lines) and eight short-separation channels (yellow rings); template optode positions projected onto the scalp. (C) Session protocol: 6-min baseline rest, 6-min sham (electrode attached, no current), four 6-min active taVNS blocks at 2, 10, 25 and 40 Hz in randomized order, and a 6-min post-stimulation rest, separated by inter-condition intervals (median 86 s, interquartile range 62--117 s) in which the next frequency was selected and the stimulation intensity re-calibrated (diamonds). fNIRS was recorded continuously and each block onset was marked in the recording (ticks). Participants were instructed to remain seated, awake and relaxed with eyes open, fixating a central cross, throughout the session.}
\label{fig:1}
\end{figure}

Participants were seated in a comfortable chair in a dimly lit room. For
each participant we recorded seven 6-min resting-state fNIRS measurements
during a single laboratory visit: one baseline resting state at the beginning of the
experiment, followed by a sham control resting state, followed by four active
taVNS conditions (i.e., resting-state fNIRS recorded during taVNS application
at 2 Hz, 10 Hz, 25 Hz, and 40 Hz; the order of the frequencies was
randomized), and a final post-stimulation resting state (Figure~\ref{fig:1}C).
Six-minute blocks were chosen because resting-state fNIRS connectivity
estimates stabilize within the first minutes of recording \citep{Geng2017-hg},
while allowing for data loss from scrubbing of periods affected by artifacts.

Sham was administered first so that it could not be affected by spill-over
effects of active stimulation and participants had no reference sensation
from active stimulation. Participants were told that they might feel the stimulation
more or less during the experiment as frequency and amplitude would change,
but were reassured that there would be ``calibration'' breaks in between to
ensure that the stimulation was not painful (see below). Before the sham block,
participants were told that the stimulation was being switched on and were
asked informally whether they felt the stimulation; most reported a sensation,
and those who did not were told that the stimulation was running. These reports
were not recorded systematically. Participants were not informed of the
active frequency. The experimenter administering the stimulation was
not blinded. Before each active stimulation condition, a calibration break was
carried out in which the participant increased the stimulation amplitude to a
clearly perceptible but not painful level \citep{Francke2026-za}.

taVNS was delivered using the CE-certified
tVNS\textsuperscript{\textregistered} E device (tVNS Technologies GmbH,
Germany), with a bipolar electrode with two titanium-iridium contacts placed
in the cymba conchae of the left ear, an area innervated predominantly by the
auricular branch of the vagus nerve \citep{Butt2020-bn}. The area was prepared
with conductive gel before electrode placement. Stimulation parameters are
reported following the minimum reporting standards for tVNS research
\citep{Farmer2020-zo}. The device delivers constant-current rectangular biphasic pulses.
For each frequency, stimulation intensity was individually calibrated to a
strong but non-painful level, corresponding to 7--8 on a 10-point
perceived-intensity/tolerability scale (visual analog scale). Pulse width was
300 $\mu$s, and stimulation was delivered continuously (i.e., without an on/off
duty cycle). Calibrated current amplitudes ranged from 0.6 to 5.0 mA in the
analyzed sample and decreased with stimulation
frequency (Supplementary Fig.~\suppfig{2}). Sessions took place between
May and September 2024 and started between 08:25 and 18:28 (median
13:49). Adverse effects were assessed by asking participants about adverse
sensations or effects, such as headache or pain, during and after the session,
with a neurologist, psychiatrist and trained clinical staff available. No adverse
events other than occasional tingling were reported.

Signal quality and device status were monitored with the
tVNS\textsuperscript{\textregistered} Research Application. The fNIRS
recording lasted a median of 52 min (range 45--62 min), including calibration
and frequency switching. A custom PsychoPy script controlled condition
timing, active-frequency randomization, and synchronization with the fNIRS
acquisition.

\subsection{fNIRS Data Acquisition}
\label{sec:fnirs-data-acquisition}

Acquisition and processing are reported following the best-practice
recommendations for fNIRS publications \citep{Yucel2021-ia}.
fNIRS data were acquired using two
synchronized NIRSport2 systems (NIRx Medizintechnik GmbH, Germany), allowing
recordings from 32 sources and 32 detectors. Optical intensity
was recorded at 760 and 850 nm with a sampling rate of 5.1 Hz. The optode
layout was designed using the fNIRS Optodes' Location Decider (fOLD) toolbox
\citep{Zimeo-Morais2018-og} and optimized to cover DMN regions, including the
medial prefrontal cortex, precuneus, bilateral angular gyri, and lateral
temporal regions. Regions of interest were defined according to the Automated
Anatomical Labeling (AAL) atlas \citep{Tzourio-Mazoyer2002-cu}, and candidate
optode positions were constrained to the international 10--20 EEG system before
optimization.

The final recording montage used 32 sources and 31 detectors.
Source--detector pairs were arranged to form 89 long-separation channels
(source--detector distance 35.5 $\pm$ 4.6 mm, range 21--42 mm, on the
registered probe), which were used to estimate cortical hemodynamic activity.
In addition, eight short-separation channels with an 8 mm source--detector
distance were included to capture superficial extracerebral signals for later
regression. These short-separation channels were created by splitting one
dedicated detector into eight fiber bundles, each paired with a nearby source.
In total, the montage comprised 97 channels and provided broad cortical
coverage with targeted sensitivity to DMN regions (Figure~\ref{fig:1}B). The
modeled sensitivity of the montage on the cortex is shown in Supplementary
Fig.~\suppfig{3}. The cap was positioned with Cz at the vertex according to
the international 10--20 system. Optode positions were the template positions
of the cap layout and were not digitized (Section~\ref{sec:dmn-connectivity}).

\subsection{fNIRS Data Preprocessing}
\label{sec:fnirs-data-preprocessing}

fNIRS data were preprocessed in MATLAB R2020a (MathWorks) with the NIRS Brain
AnalyzIR toolbox \citep{Santosa2018-qb} (GitHub snapshot of 29 February
2024, with custom modifications to loading, short-channel regression and
region-averaging functions) and QT-NIRS \citep{Hernandez2020-ao} for
signal-quality assessment. All statistical analyses were run in Python 3.13
with NumPy, SciPy and pandas (versions pinned in the analysis repository). Each
block was defined as the 340 s beginning 10 s after its condition marker, so
that 10 s at either end of the nominal 6-min block were discarded, and every
block was processed independently with the same pipeline.

Scalp Coupling Index (SCI) and Power Spectral Peak (PSP) criteria
\citep{Pollonini2014-cd,Pollonini2016-xu} were used to ensure data
quality. Raw intensity signals were band-pass filtered in the cardiac range
(0.5--2.33 Hz) and divided into non-overlapping windows of 15 samples (2.95
s). A window was good when SCI $\geq$ 0.7 and PSP $\geq$ 0.1, and a channel
was retained when at least 60\% of its windows were good. A block was
retained when at least 63 of the 89 long-separation channels (70\%) were
retained. Windows in which fewer than 70\% of the retained long channels were
good were removed from the analysis (scrubbing), and a block had to keep at
least 210 s of data to be included in the analysis. A participant was excluded
when any of the seven blocks failed these criteria or when a block had no
retained short-separation channel, because the physiological-noise
regression requires one. Under these criteria four MDD participants and five HC
were excluded (Supplementary Fig.~\suppfig{1}). In the retained 266 blocks
(across all participants), the median number of good long channels was 81
(range 63--89), the median number of good short channels 6 (1--8), and the
median retained duration 339 s (236--339 s).

Raw intensity signals of the retained channels were converted to optical
density \citep{Scholkmann2014-tp}. Motion artifacts were corrected with
temporal derivative distribution repair (TDDR) \citep{Fishburn2019-py}
and discrete wavelet filtering \citep{Molavi2012-ak} using a sym8 basis
over six decomposition levels, with wavelet coefficients more than four
standard deviations from zero at their decomposition level set to zero. The
coarsest scaling coefficients were removed in this step, which removes slow
fluctuations and acts as an implicit high-pass filter (below about 0.04 Hz
at this sampling rate and decomposition depth); the sensitivity of the
results to this step is examined in the Supplementary Results. The corrected
optical density was converted to oxygenated hemoglobin concentration changes
(HbO) with the modified Beer--Lambert law \citep{Delpy1988-bl} using a partial
pathlength factor of 0.1 for both wavelengths. We analyzed HbO. Results for
deoxygenated (HbR) and total hemoglobin (HbT) are provided in the Supplementary
Results.

Systemic physiological contributions were then attenuated channel by channel.
The retained short-separation channels and the available long channels at the
FT9--F9 and FT10--F10 positions over the temporal muscles, which have no
modeled sensitivity to the brain (Section~\ref{sec:dmn-connectivity}), were
combined into one nuisance-signal matrix. A principal
component (singular value) decomposition of this matrix retained the
components accounting for at least 90\% of its variance (median three), and
their span, together with an intercept, was removed from every other retained
channel by autoregressive iteratively reweighted least squares (AR-IRLS). The
residuals were used for all subsequent analyses, and the nuisance channels
themselves were not residualized. Two further long channels with negligible
modeled brain sensitivity, at the P9 and P10 positions (0.4\% and 0.1\% of
their sensitivity on the brain), were held out of the regression and used as
extracerebral control signals.

\subsection{DMN Connectivity}
\label{sec:dmn-connectivity}

Channels were assigned to DMN nodes on the basis of a photon-transport
forward model. The template optode
positions of the montage (identical for all participants) were registered to
the ICBM152 head model in Cedalion \citep{Middell2026-rh}, photon fluence was
simulated for every optode with Monte Carlo eXtreme \citep{Fang2009-uk}
using $10^{8}$ photons per optode, and the channel sensitivity to each brain
vertex was computed by the adjoint method and aggregated over the 600 parcels
of the Schaefer parcellation \citep{Schaefer2018-uj} with their network
labels \citep{Yeo2011-tg}. Four nodes were defined from the parcels
of the default network and its posterior medial border: the medial prefrontal
cortex (mPFC; default-network medial prefrontal parcels), the inferior
parietal lobule (IPL; default-network inferior parietal parcels), the dorsal
posterior parietal cortex (dPPC; superior parietal parcels of the dorsal
attention network and precuneus parcels of the control network, the region to
which the posterior medial channels of this montage are most sensitive) and
the lateral temporal cortex (LTC; default-network lateral temporal parcels).
Each channel received, for each node, a weight equal to its specificity
(the share of its brain sensitivity that falls on the node's parcels)
multiplied by its brain sensitivity (the share of its total sensitivity that
falls on the brain), was assigned exclusively to the node with the largest
weight, and was dropped from a node when its weight was below 1\%.
This gave 8 mPFC, 7 IPL, 8 dPPC and 11 LTC channels (34 of the 89 long
channels); the FT9--F9 and FT10--F10 channels have zero brain sensitivity,
and short-separation channels never enter a node. The sensitivity of the
montage on the cortex and the node assignment are shown in
Supplementary Fig.~\suppfig{3}.

The framework for deriving DMN FC-pattern distance from the fNIRS signals is
summarized in Figure~\ref{fig:2}. For each participant and block, the
residualized HbO signals of the retained channels of a node were
averaged with the renormalized weights, and a node required at least two
retained channels (retained counts, median and range: mPFC 8, 4--8;
IPL 6, 2--7; dPPC 7, 3--8; LTC 11, 8--11). Functional connectivity was
computed as the robust correlation \citep{Shevlyakov2011-tp} between the
four node time series over the retained samples, yielding a 4 $\times$ 4 matrix
per participant and block. The six unique connections (mPFC--IPL, mPFC--dPPC,
IPL--dPPC, mPFC--LTC, IPL--LTC, dPPC--LTC) were used for the distance-based
analyses. The control channels were correlated pairwise with the node signals
and with each other but never entered the four-node estimator.

\subsection{Healthy-Control DMN Template and FC-Pattern Distance}
\label{sec:healthy-control-dmn-template-and-fc-pattern-distance}

To quantify deviation from healthy DMN organization, an HC
reference template was constructed from the baseline block by averaging the
six unique edges of the 4 $\times$ 4 connectivity matrices over the 19 HC
participants (arithmetic mean of the correlation coefficients). The six edges
of each MDD participant and condition were compared with this template using
correlation distance (1 $-$ Pearson r); lower values indicate a DMN FC pattern
more similar to the HC reference. Distances were computed for baseline, sham,
each active stimulation frequency (2, 10, 25 and 40 Hz) and the
post-stimulation rest. The correlation distance is invariant to uniform
positive scaling of the edges and to shifts common to all
edges. It therefore captures similarity in the relative connectivity pattern
rather than absolute connectivity strength.

The clinical relevance of the baseline DMN configuration was assessed as the
association between each MDD participant\textquotesingle s baseline
FC-pattern distance and depressive symptom severity, using Spearman rank
correlation ($\rho$) with a two-sided permutation test (10,000 permutations of the
severity scores). The 17-item HAMD was defined as the primary severity
measure. Two 95\% confidence intervals are reported for the correlation.
The first resamples the 19 MDD participants with the HC template held fixed
(10,000 resamples; Figure~\ref{fig:3}). The second resamples both groups and
rebuilds the HC template in every draw (10,000 draws). The second interval includes the
sampling uncertainty of the reference itself. Robustness was further evaluated by
omitting each MDD participant in turn, by reconstructing the template while
omitting each HC participant in turn (with the Spearman correlation between
the original and the leave-one-HC-out distance ranks as a stability measure),
by comparing the whole-network association with the associations of the
absolute deviation of each edge from its template value, and by recomputing
the five-edge distance after removing each edge
($\Delta\rho = \rho_{\mathrm{edge\ removed}} - \rho_{\mathrm{all\ edges}}$,
positive when the association is stronger without the edge). Bootstrap
confidence intervals of these edge-level estimates used the fixed-template
resampling.

\subsection{Candidate Frequency Selection}
\label{sec:candidate-connectivity-defined-frequency-selection}

\begin{figure}[!tp]
\centering
\includegraphics[width=\textwidth]{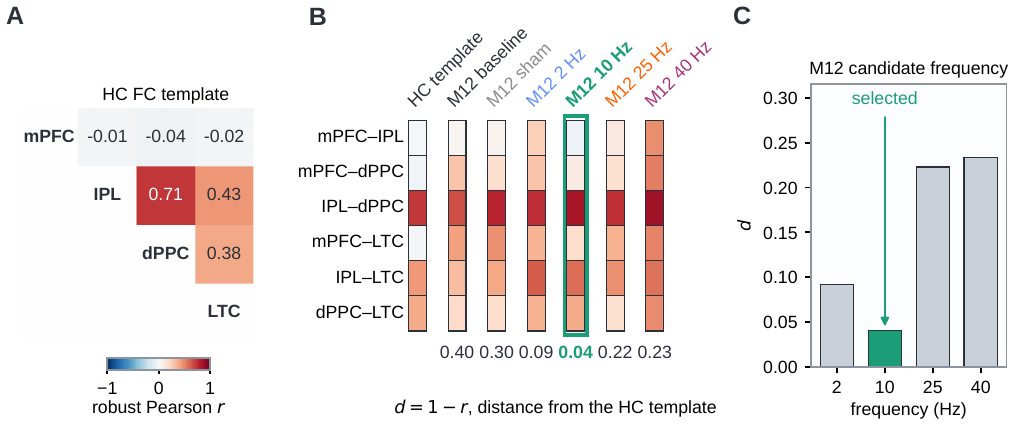}
\caption{\textbf{Quantifying DMN deviation from the healthy template and
choosing the candidate frequency.} The input to the
framework is the quality-controlled, motion-corrected and physiological-noise-corrected HbO signal of each 6-min block, averaged with the forward-model channel weights into one time course per DMN node (mPFC, medial prefrontal cortex; IPL, inferior parietal lobule; dPPC, dorsal posterior parietal cortex; LTC, lateral temporal cortex). (A) Robust Pearson correlations between the four node time courses give a 4 $\times$ 4 functional-connectivity matrix per participant and block, of which the six unique edges (upper triangle) are used. Shown is the HC baseline functional-connectivity template; each cell is the arithmetic mean of one of the six edges over the baseline blocks of the 19 healthy controls, and this template serves as the reference for all conditions and all MDD participants. (B) The six-edge pattern of each block of a participant is compared with the template by the correlation distance $d = 1 - r$; smaller values indicate a more HC-like pattern. Shown are the template and the patterns of an example MDD participant (M12), the participant with the largest reduction in distance from baseline to the candidate frequency, at baseline, during sham and during each active taVNS condition, with their distances; sham is a control condition and not a candidate frequency. M12 is the clearest case in the sample: across the 19 MDD participants, the median reduction in distance from baseline to the candidate frequency was 0.04, and for five participants the candidate frequency was not closer to the template than baseline (Section~\ref{sec:frequency-dependent-dmn-responses-and-candidate-frequency-selection}). (C) Among the four active frequencies, the one with the smallest distance is the participant\textquotesingle s candidate frequency (framed column in B, colored bar in C).}
\label{fig:2}
\end{figure}

Participant-specific candidate-frequency selection is summarized in
Figure~\ref{fig:2}. Sham was treated as a control condition rather than as
a candidate stimulation frequency. For each MDD participant (all 19 had valid
data at baseline and all four active frequencies), the FC-pattern distance
to the HC template was computed at 2, 10, 25 and 40 Hz, and the active
frequency with the smallest distance, that is, the most healthy-like pattern
(see the rationale in the Introduction), was defined as that
participant\textquotesingle s candidate frequency.
This definition is descriptive and within-session.
The advantage of an active condition over a reference condition was defined
as $\mathrm{advantage} = d_{\mathrm{reference}} - d_{\mathrm{active}}$, where $d$ is
the distance to the HC template, so that positive values indicate
that the active condition was closer to the HC template than the reference. We
report the advantage over baseline for each active frequency
(Figure~\ref{fig:4}B) and the advantage of the candidate frequency over
baseline and over sham (Figure~\ref{fig:5}); the comparisons with baseline are
descriptive. The advantage over sham was tested with a selection-adjusted
permutation test that accounts for choosing the minimum of four active
conditions (Supplementary Methods). Two post hoc checks of the selection,
the same test in the controls and a split-half consistency analysis
(repeated with a gap between the halves), are
described in the Supplementary Methods.

\subsection{Robustness and Sensitivity Analyses}
\label{sec:sensitivity-analyses}

The pipeline described above was developed from exploratory analyses of
these recordings. To show how far the baseline association depends on its
choices, a set of variants was specified, each changing one element of the
primary analysis: the sample (participants at the margins of the quality
criteria excluded or included), the nuisance model (without the extracerebral
regressors), the handling of slow fluctuations (an explicit high-pass filter
at 0.04 Hz or 0.01 Hz in place of the wavelet scaling removal, or the slow
fluctuations kept) and the chromophore (HbR, and HbT formed before the
regression). In addition, an alternative pipeline that differs in several
steps (AAL-based channel weights, a more conservative channel criterion and
regression on the region time series) was analyzed on its own cohort. For
every variant the four-node analysis was repeated and the Spearman correlation
with symptom severity is reported with its template-rebuilding bootstrap
interval and a nominal permutation p value (Supplementary Table~\supptab{3})
as descriptive sensitivity analyses of the primary association test. The
specification of the variants, a diagnostic of the residual HbO--HbR coupling
and a secondary analysis of the change from baseline to the final rest block
in both groups are described in the Supplementary Methods.

\section{Results}
\label{sec:results}

\subsection{Baseline Network Deviations and Symptom Associations}
\label{sec:baseline-network-deviations-and-symptom-associations}

\begin{figure}[!tp]
\centering
\includegraphics[width=\textwidth]{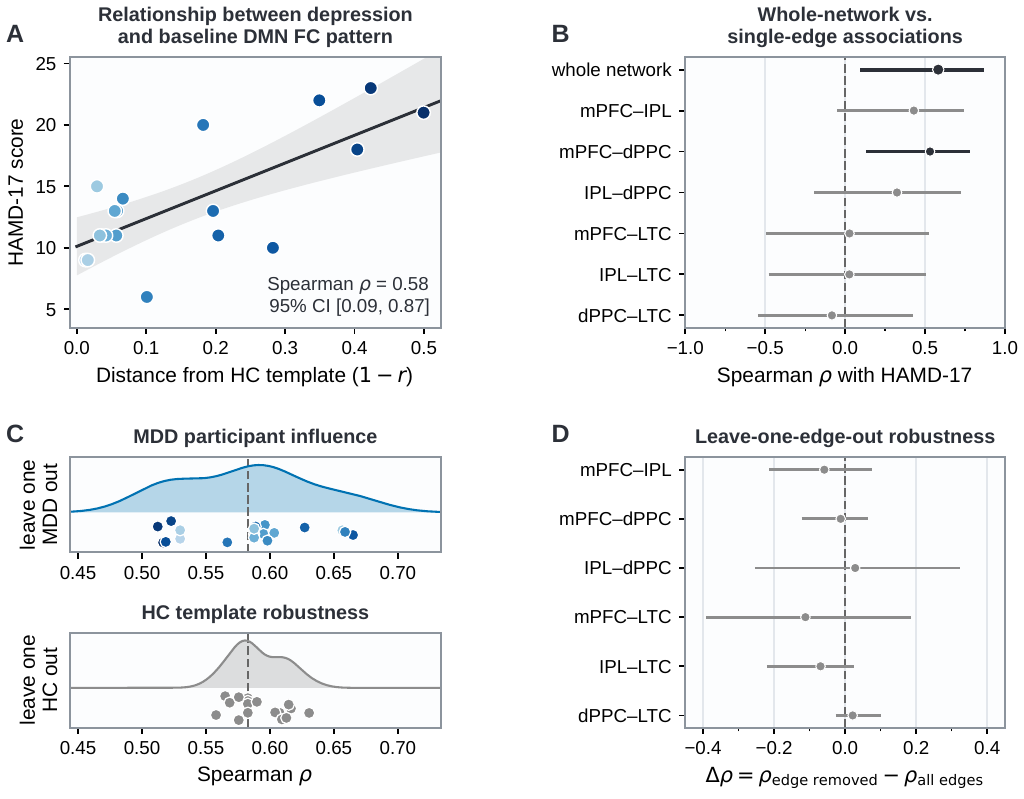}
\caption{\textbf{Baseline deviation from the healthy DMN functional-connectivity
pattern is associated with depression severity.} (A) HAMD-17 score as a function
of baseline DMN FC-pattern distance from the HC template, quantified as
correlation distance (1 $-$ Pearson r) across the six unique DMN edges. The
line and band depict the estimated least-squares fit (n = 19, two-sided
permutation p = 0.011). The confidence interval (CI) in panel A was computed by
resampling the MDD participants with the HC template held fixed. The
CI computed by additionally resampling the controls (and
thus rebuilding the HC template) is [$-$0.01, 0.86] (see
Section~\ref{sec:baseline-network-deviations-and-symptom-associations}).
Points are colored by the rank of the participant\textquotesingle s baseline
distance (light to dark blue). (B) Spearman associations with HAMD-17 for the
whole-network distance and for the absolute deviation of each edge from its
template value, with 95\% fixed-template bootstrap intervals (black where the
interval excludes zero). (C) Top: the correlation after omitting each MDD
participant in turn (one point per omitted participant, colored as in A).
Bottom: the correlation after omitting each control in turn, rebuilding the
HC template from the remaining 18 controls and recomputing all MDD distances
against it (one point per omitted control, gray). Curves are kernel density
estimates of the 19 values. The dashed line is the full-sample $\rho$. The
ordering of the MDD participants by distance was stable across the rebuilt
templates (rank correlation with the full-template ordering 0.97 to 1.00).
(D) Change in the whole-network association when each edge is removed in turn
and the distance is recomputed from the remaining five edges
($\Delta\rho = \rho_{\mathrm{edge\ removed}} - \rho_{\mathrm{all\ edges}}$),
with paired bootstrap intervals. The dashed line marks no change. The change
ranged from $-$0.11 to +0.03 and every interval included zero (gray, as in B).
mPFC, medial prefrontal cortex; IPL, inferior parietal lobule; dPPC, dorsal
posterior parietal cortex; LTC, lateral temporal cortex.}
\label{fig:3}
\end{figure}

Baseline distances were widely spread in both groups (MDD: median 0.07,
interquartile range 0.04--0.24, against the full template; HC: median 0.15,
0.06--0.33, against the mean pattern of the other 18 controls; Supplementary
Fig.~\suppfig{4}A), and the groups did not differ (Mann--Whitney U = 146,
p = 0.32). However, controls were descriptively more heterogeneous than the
MDD subjects (mean
pairwise pattern distance between participants 0.42 versus 0.28).
 As depicted in Figure~\ref{fig:3}A, MDD participants whose
baseline DMN
configuration (i.e., the resting-state functional connectivity pattern among
the four DMN areas: mPFC, IPL, dPPC, and LTC) was less similar to the healthy
control template (i.e., the reference functional connectivity pattern computed
on the basis of the 19 HC participants) tended to show more severe MDD
symptoms (i.e., higher HAMD-17 scores: Spearman $\rho$ =
0.58, two-sided permutation p = 0.011). The 95\% bootstrap interval for this
effect was [0.09, 0.87] with the HC template held fixed and [$-$0.01, 0.86]
when both groups were resampled and the template rebuilt in each draw. The
association was similar after adjusting for age and sex (partial Spearman
$\rho$ = 0.55, p = 0.018). Leave-one-MDD-out correlations ranged
from 0.51 to 0.66, leave-one-HC-out templates gave correlations of 0.56 to
0.63, and the ordering of MDD participants by distance was stable across
leave-one-HC-out templates (mean rank correlation 0.99, minimum 0.97;
Figure~\ref{fig:3}C). These analyses indicate that the association was not
driven by any single MDD participant or control.

At the level of region-to-region functional connectivity, the
deviation of the mPFC--dPPC edge from its HC template counterpart showed the
clearest association with HAMD-17 ($\rho$ = 0.53, 95\% fixed-template
bootstrap interval [0.13, 0.78]), followed by mPFC--IPL ($\rho$ = 0.43 [$-$0.05, 0.75],
interval including zero), whereas the other edges showed no clear association
($\rho$ between $-$0.08 and 0.33, all intervals including zero; Figure~\ref{fig:3}B).
Removing any single edge changed the whole-network association by
between $-$0.11 and +0.03 (Figure~\ref{fig:3}D; recomputed $\rho$ between
0.47 and 0.61, every interval of the change including zero), indicating
that the association was not carried by any single connection.

\subsection{Frequency-Dependent DMN Responses and Candidate Frequency Selection}
\label{sec:frequency-dependent-dmn-responses-and-candidate-frequency-selection}

\begin{figure}[!tp]
\centering
\includegraphics[width=\textwidth]{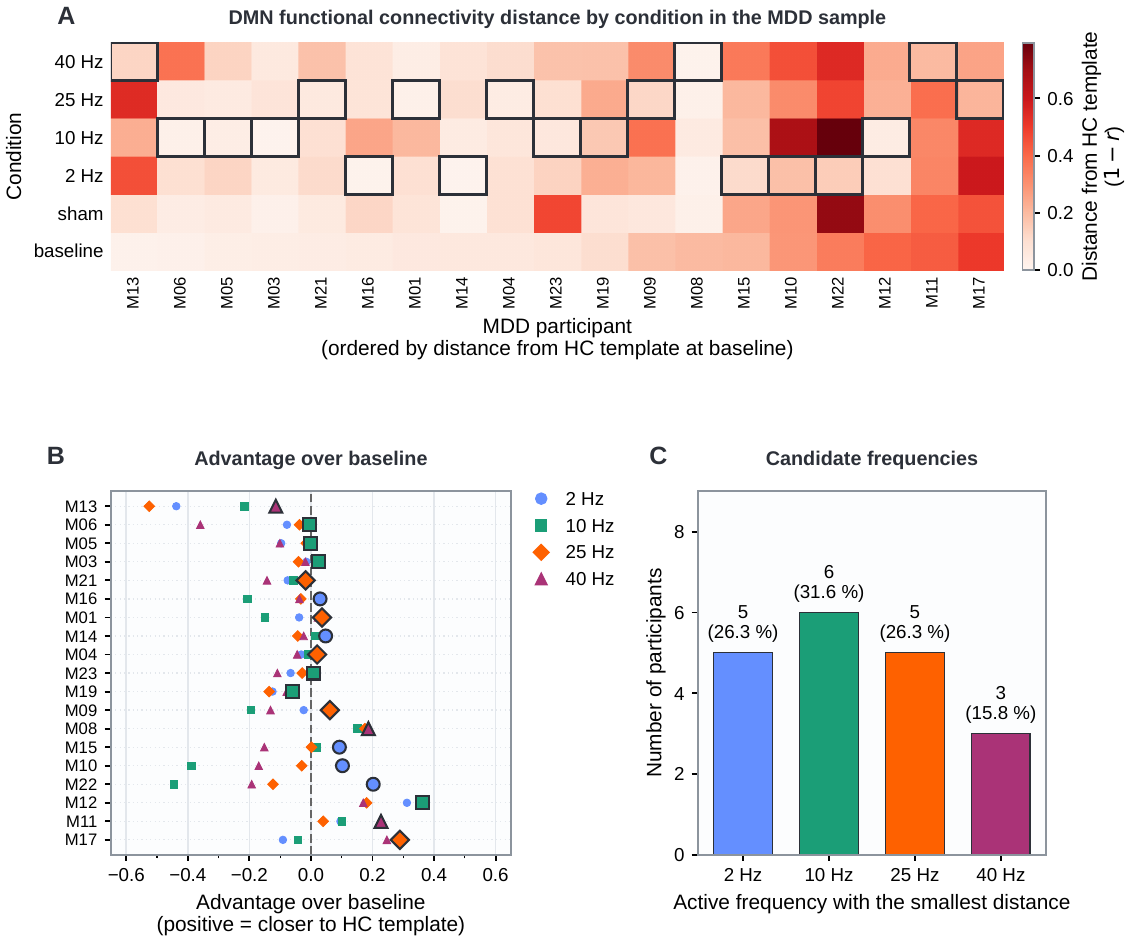}
\caption{\textbf{DMN FC-pattern distance by condition and candidate
frequencies in the MDD sample.} (A) Distance
from the HC baseline template (correlation distance, 1 $-$ r) for every MDD
participant (columns, ordered by baseline distance) and condition (rows
from the bottom: baseline and sham, in session order, then 2, 10, 25 and
40 Hz, whose order was randomized). Redder
cells are farther from the template. Black outlines mark each
participant\textquotesingle s active frequency with the smallest distance, the
candidate frequency. (B) Advantage over baseline (baseline minus active
distance) for each active frequency (same participant order as in A). Positive
values indicate that the active frequency was closer to the HC template than
baseline, the dashed line marks no advantage, and the larger,
black-outlined symbols mark the candidate frequency. (C) Number of participants
for whom each frequency was the candidate frequency (2 Hz 5/19, 10 Hz 6/19, 25 Hz 5/19,
40 Hz 3/19).}
\label{fig:4}
\end{figure}

DMN FC-pattern distances varied across participants and active frequencies
(Figure~\ref{fig:4}A--B). Within participants, the four active frequencies gave
distances of different size relative to baseline, but we detected no overall
difference among the four active frequencies (medians 0.10--0.18 against a baseline median of 0.07; Friedman test,
p = 0.49).

Candidate frequencies were heterogeneous: 2 Hz for
5 of 19 participants (26.3\%), 10 Hz for 6 (31.6\%), 25 Hz for 5 (26.3\%) and
40 Hz for 3 (15.8\%) (Figure~\ref{fig:4}C). No single frequency was
selected for a majority of participants. The median margin between
the best and the second-best frequency was 0.04. The candidate frequency
was closer to the HC template than baseline in 14 of 19 MDD participants and
closer than sham in 15 of 19 (closer than both in 13 of 19; median advantages
0.04 over baseline and 0.05 over sham; Figure~\ref{fig:5}A--B). However, the advantage over sham was not
larger than expected by chance from selecting the minimum of four conditions
(selection-adjusted permutation p = 0.81; Figure~\ref{fig:5}C).

\subsection{Exploratory and Sensitivity Analyses}
\label{sec:results-split-half}

\begin{figure}[!tp]
\centering
\includegraphics[width=\textwidth]{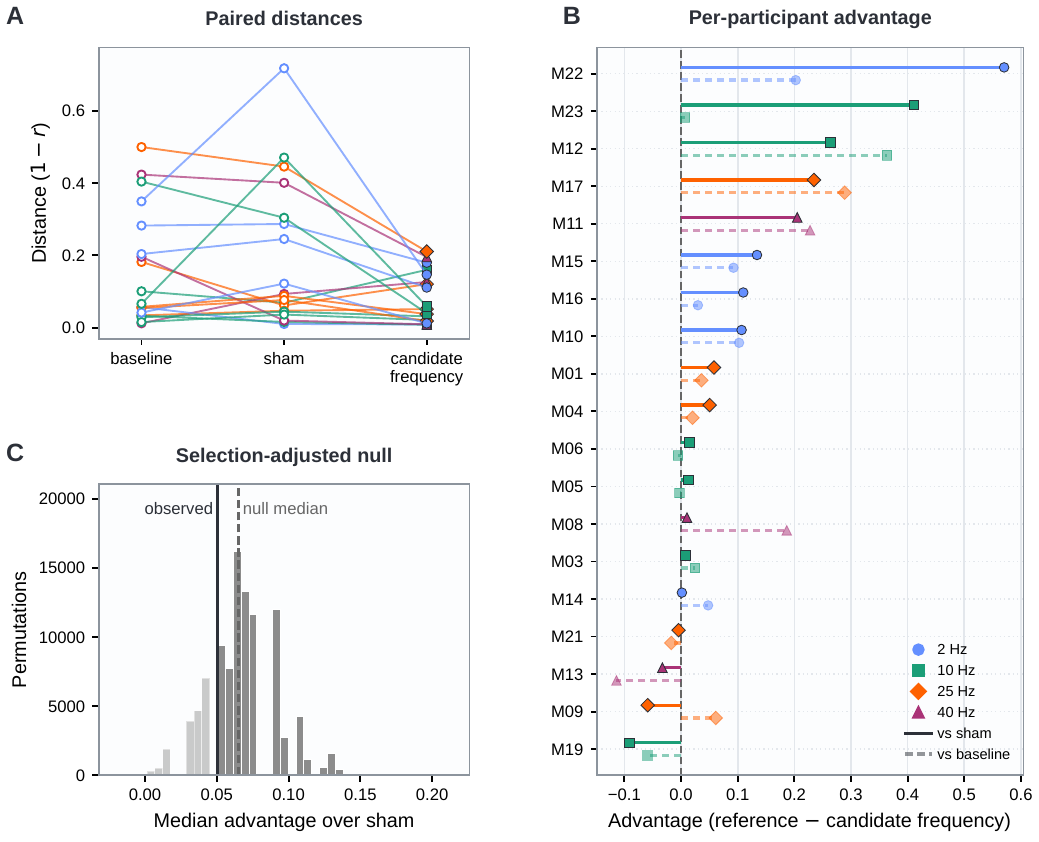}
\caption{\textbf{Candidate frequency versus baseline and sham in the MDD
sample.} (A) Distance from the HC template (correlation distance, 1 $-$ r) at
baseline and in the sham block (open circles) and at each participant\textquotesingle s
candidate frequency (filled symbols), colored by the candidate frequency.
(B) Advantage of the candidate frequency over sham (solid lines) and over baseline
(dashed, lighter lines), defined as the reference distance minus the distance at the candidate frequency,
one row per participant, ordered by the advantage over sham. Positive values
indicate that the candidate frequency was closer to the HC template than the reference,
and the vertical dashed line marks no advantage. The candidate frequency was closer than sham in 15 of 19 participants (Wilcoxon p = 0.007, not adjusted for the
best-of-four selection), closer than baseline in 14 and closer than both in 13
(median advantages 0.050 over sham and 0.036 over baseline). (C) Null distribution of the median advantage
over sham under best-of-four selection (100,000 permutations), with the observed
median (solid line, 0.050) and the null median (dashed line, 0.065). Darker
bars mark permutations at or above the observed median, and their proportion is
the selection-adjusted p = 0.81.}
\label{fig:5}
\end{figure}

We conducted two post hoc analyses (see Supplementary Methods). First, to test
whether the candidate frequency is consistent within a session, we split every
block into two halves and selected the candidate frequency on each of them
separately. The selected candidate frequency was the same for both block halves
in 12 of 19 MDD participants (compared to 4.75 expected by chance; binomial
p $<$ 0.001) and in 8 of 19 controls (p = 0.08). In addition, the ranking of
the four active distances agreed between both block halves (median Spearman
$\rho$ = 0.80 in MDD and 0.40 in HC). Further, on the second half, the
candidate frequency selected on the first half had a larger advantage over sham
than a randomly chosen frequency in MDD (median 0.03 versus $-$0.01; p = 0.011)
but not in controls (p = 0.22). When 20 to 60 s were left out between the halves
(to limit temporal autocorrelation), agreement was similar, but this advantage
in MDD was less stable (p = 0.013 to 0.081; Supplementary Results). Second, we applied the same
selection procedure to healthy controls, each measured against a healthy
template constructed on the basis of the other 18 healthy control participants.
The candidate frequency was closer to the healthy template compared to
baseline in 15 of 19 controls (median advantage 0.06) and closer than sham in 14
of 19 (0.03; selection-adjusted p = 0.57; Supplementary Fig.~\suppfig{5}).

\subsubsection{End-of-Session Change}
\label{sec:results-end-of-session}

From baseline to the final rest, the
distance from the HC template increased slightly in both groups (mean change
+0.06 in MDD and +0.02 in HC), with no detectable difference between them
(contrast +0.04, 95\% bootstrap interval [$-$0.14, 0.21]; Supplementary
Results).

\subsubsection{Robustness of the Baseline Association}
\label{sec:results-sensitivity}

The baseline association was similar when participants at the margins of the
quality criteria were excluded or included, when the extracerebral regressors
were omitted, and in an alternative pipeline analyzed on its own cohort
(HAMD-17 $\rho$ between 0.49 and 0.63 across these variants; Supplementary
Table~\supptab{3}). It required the removal of very slow signal
fluctuations: an explicit 0.04 Hz high-pass filter reproduced it ($\rho$ =
0.64, 95\% bootstrap interval [0.11, 0.86]), a 0.01 Hz filter weakened it ($\rho$ = 0.34 [$-$0.34, 0.79]) and
leaving these fluctuations in the signal removed it ($\rho$ = $-$0.08 [$-$0.63,
0.50]). It was not clearly reproduced in the other chromophores (HbR $\rho$ =
$-$0.08 [$-$0.59, 0.54]; HbT $\rho$ = 0.34 [$-$0.25, 0.76]), although the paired
differences from HbO had wide intervals and do not establish a difference
between chromophores. After the regression, HbO and HbR remained positively
coupled at the parietal and temporal nodes, with correlations comparable in
magnitude to those of the held-out extracerebral channels. Exploratory
analyses of the other networks covered by the montage did not yield significant
associations after correction for multiple comparisons (p $\geq$ 0.33;
Supplementary Fig.~\suppfig{6}). Full results of the
sensitivity variants, the HbO--HbR coupling diagnostic, the network analysis
and the change from baseline to the final rest are given in the Supplementary
Results.

\section{Discussion}
\label{sec:discussion}

In the present study, we used an fNIRS-based framework for
characterizing DMN connectivity across different taVNS frequencies in MDD.
The goal was to lay the groundwork for individualized frequency selection as
an alternative to conventional fixed-frequency protocols.
Our investigation delivered two main results. First, the deviation of a
participant\textquotesingle s baseline DMN connectivity pattern from a
healthy-control reference was associated with depressive symptom severity.
Second, connectivity patterns varied considerably across active stimulation
blocks, within and between participants, so that a single candidate frequency (i.e., the active stimulation condition with the most healthy-like
pattern) could
be identified for each participant. The candidate frequency differed from person
to person, and no single frequency was favored at the group level.
However, the same candidate frequency was selected in both halves of the
recordings in most MDD participants (12 of 19). The frequency response
profiles thus showed within-session consistency, and they do not support a
single default frequency that serves equally well for all participants. In addition, and contrary to our expectations, the MDD and HC
groups drifted slightly away from the healthy reference over the session, with
no detectable difference between them (Supplementary Results,
Supplementary Fig.~\suppfig{4}). Taken together, our results indicate that
fNIRS-derived DMN functional connectivity can provide a candidate marker of
depression symptom severity for use in neuromodulation studies.

\subsection{MDD Symptom Severity and Baseline DMN Distance from Controls}
\label{sec:reproducibility-and-specificity}

MDD participants with more severe symptoms showed a larger baseline
distance from the HC template (i.e., the average DMN connectivity pattern of
the controls). Our results thus indicate that, in MDD participants, this
distance is a correlate of symptom severity. Furthermore, sensitivity analyses
indicated that the baseline association between DMN functional connectivity
distance from the healthy template and symptom severity persisted across
several sample and pipeline variants. The association was similar when
participants at the margins of the quality
criteria were added or removed, when the extracerebral regressors were omitted,
or when the forward-model channel weights were replaced by an atlas-based
weighting with stricter channel criteria. Moreover, exploratory analyses of
the other networks covered by our fNIRS montage did not yield significant
associations with MDD severity after correction for multiple comparisons
(Supplementary Fig.~\suppfig{6}), which is in line with
the DMN being the network most consistently tied to the core symptoms of MDD
\citep{Zhang2025-ag}. There is broad consensus that the DMN is mainly implicated in
self-referential processing \citep{Buckner2008-ng,Andrews-Hanna2014-xa}, and
its activity and the connectivity among its nodes have been linked to
rumination, a core feature of MDD \citep{Berman2011-jb,Hamilton2015-ki,
Jacob2020-yq}. Given that DMN connectivity has also been related to
treatment response in MDD \citep{Korgaonkar2020-er,Long2025-fu}, our results
indicate that comparing a participant\textquotesingle s individual
configuration of DMN connectivity with a healthy reference (as opposed to
relying on overall hyper- or hypoconnectivity) could deliver a plausible
readout for neuromodulation
studies in depression.

\subsection{Toward Network-Informed Frequency Selection}
\label{sec:toward-network-informed-frequency-selection}

Indeed, a central question in network-informed parameter selection for
neuromodulation concerns the definition of a neuro- and/or psychophysiological
target state space that captures favorable systemic responses
\citep{Badran2018-va}. In our study, we defined favorable outcomes in terms of
the similarity between a participant\textquotesingle s six-edge DMN pattern and
that of an HC reference template, building on reports that antidepressant
treatment normalizes aberrant DMN dynamics in MDD \citep{Tian2020-ao}. The
baseline association described above supports the clinical relevance of this
state space. Accordingly, following our rationale that a frequency with a
favorable effect should move the DMN pattern toward the healthy reference, we
treated the active frequency with the most healthy-like pattern as each
participant\textquotesingle s candidate frequency. Within this space, connectivity patterns varied across active
stimulation blocks in a participant-dependent manner: 10 Hz was the candidate
frequency for about one third of the participants (6 of 19), the conventional 25
Hz and 2 Hz for about one quarter each (5 of 19), and 40 Hz for only 3 of 19.
Exploratory analyses did not identify a clear association between
calibrated stimulation intensity and connectivity changes (Supplementary
Results).
These findings are in line with studies showing that taVNS can modulate
large-scale networks \citep{Fang2016-ou,Parente2024-jf}, and they extend a
growing body of literature indicating that brain responses to taVNS depend on
stimulation parameters \citep{Yakunina2017-gw,Sclocco2020-sd}.
Moreover, the lack of comparable results across taVNS studies may relate to
individual differences in the response to stimulation parameters, as well as
to anatomical differences and physiological states \citep{Farmer2020-zo}.

This notion is supported by our finding that, while we detected no group-level
difference between the frequencies, the participant-specific candidate frequencies were consistent across halves of the recordings in the MDD group. Our findings
therefore support investigating individualized frequency selection as an
alternative to the current practice, in which one frequency, most often 20 or 25 Hz, is
applied to all participants \citep{Farmer2020-zo,Sun2026-qr}.

\subsection{Limitations and Future Directions}
\label{sec:clinical-methodological-implications-and-limitations}

Several limitations constrain the interpretation of these findings. First, this pilot study only included a small
number of participants, in both HC and MDD groups. Accordingly, the healthy
template is estimated from only 19 controls, and once its sampling error is
included in the analysis, the lower bound of the confidence interval of the
baseline association estimate is close to zero. Nevertheless, the association
was not driven by any single control participant, as leave-one-HC-out
templates still showed correlations ranging from 0.56 to 0.63. Second,
the template is the average pattern of the controls, around which individual
controls varied more than the patients
(Section~\ref{sec:baseline-network-deviations-and-symptom-associations}).
This indicates that the distance from the HC template is currently supported as
a severity correlate within the MDD group only, and not as a marker that
reliably separates the groups at baseline. This highlights the necessity for
larger normative reference samples. Pooling resting-state recordings across
studies or sites would require the same or a comparable montage, or a transfer
of the template to a montage-independent representation such as parcel-level
connectivity derived from a forward model or, in the future, a representation
learned by an fNIRS foundation model \citep[e.g.,][]{Jung2025-fn};
however, this approach remains to be validated in more detail. Open fNIRS
resources with channel positions in a common standard space
\citep{Posso-Murillo2026-bt} would make such normative references
possible, although this endeavor is beyond the scope of the current
study.

Third, our current experimental design limits what the within-session results
can show. Sham always followed the baseline and preceded the active blocks, so
that it could not be affected by spill-over effects of active stimulation and
participants had no reference sensation from active stimulation
(Section~\ref{sec:tavns-stimulation-and-experimental-paradigm}). Only the order
of the four active frequencies was randomized, and the fixed position of sham
prevents a separation of stimulation from time effects. At the same time,
establishing the reproducible difference between blocks within one session as a
stimulation-specific effect remains challenging: each frequency was
delivered once per participant, and the controls showed a weaker version of
the same reproducibility. In addition, blinding to sham relied on instruction
rather than on a matched percept and was not assessed formally, and the
experimenter and the analysts were not blinded. Selection and characterization
of the candidate frequency took place in the same session, and within the same
data the advantage of the candidate frequency over the sham block did not exceed what
selecting the best of four conditions produces by chance. Future research could
address these points directly: the candidate frequency defined in one session could be
evaluated in a second session against a fixed frequency and against sham, with
sham delivered as stimulation of the earlobe \citep{Farmer2020-zo}, all
conditions in counterbalanced order and a blinded experimenter.

Fourth, some methodological considerations arise from the fNIRS signal. The
baseline association depended on the removal of very slow hemodynamic
fluctuations: an explicit 0.04 Hz high-pass filter reproduced it, a 0.01 Hz
filter weakened it, and without a filter it was absent. Fluctuations below
about 0.04 Hz in the optical signal include infraslow oscillations of cortical
origin as well as slow changes in vascular tone and autonomic activity
\citep{Shahdadian2022-cx,Scholkmann2014-tp}, so the present data cannot say
which of these the association depends on. Moreover, the association was not
clearly reproduced with HbR or HbT. This may partly reflect the small amplitude
of the HbR signal, but a residual systemic contribution to HbO is also possible,
and the present data do not allow a clear interpretation. Although the preprocessing pipeline
incorporated short-separation regression and additional extracerebral signal
correction to reduce systemic contributions, concurrent peripheral
physiological measurements, such as heart rate, respiration and blood
pressure, were not available, so residual systemic influences on the
fNIRS-derived connectivity measures cannot be entirely excluded. Future
studies incorporating concurrent physiological monitoring and complementary
hemodynamic measures could further characterize the neural and systemic
contributions to the observed connectivity patterns, and determine how
retaining or removing slow fluctuations influences the association, while
assessing the cortical, vascular and autonomic contributions to these
fluctuations. Autonomic measures such as heart-rate
variability, which have been proposed as markers of vagal engagement
\citep{Badran2018-va,Farmer2020-zo}, could also help narrow down whether the
DMN responses observed here are accompanied by frequency-dependent changes in
autonomic tone, and whether central and peripheral response profiles converge
on the same parameters.

Fifth, optode positions were template positions rather than digitized coordinates, so
the forward-model weights describe the montage rather than each
participant\textquotesingle s head. Digitized optode positions would allow
participant-specific forward models, and a montage with denser coverage of the
other networks would permit a direct test of network specificity. Finally, the MDD sample
was free of antidepressant medication and limited to the mild-to-moderate range by design; thus it is
unclear how these findings generalize to medicated patients or to severe
depression, which a second study in a broader clinical sample, with illness
duration and treatment history included in the analysis, could
address.

\section{Conclusion}
\label{sec:conclusion}

The present study characterized fNIRS-derived DMN connectivity across different
taVNS frequencies in major depressive disorder. MDD baseline deviation from the
healthy-control connectivity pattern was associated with symptom severity and
was similar across several sample and pipeline variants. Frequency-specific
DMN responses differed between participants and showed within-session
consistency in the MDD group, whereas no single frequency was favored at the group
level.

Our findings indicate that fNIRS offers a portable and comparatively
scalable approach for repeated monitoring of cortical network responses to
taVNS \citep{Ho2020-ws}. Furthermore, characterizing DMN connectivity
configuration as a distance from a healthy reference constitutes a promising
and interpretable network-level measure that can be evaluated repeatedly across
candidate parameters. The present work adds a documented pipeline for that
measure, and a set of sensitivity analyses that any future
application of the framework can reuse. As there is currently no consensus on
biomarkers that could guide the choice of stimulation parameters
\citep{Farmer2020-zo}, such a measure constitutes a promising candidate for
this role. Our results support investigating network-informed, individualized
rather than fixed frequency selection, which will require a more robust and
representative reference pattern, based on larger normative samples.

\section*{Declarations}
\label{sec:declarations}

\subsection*{Ethical Approval}
\label{sec:ethical-approval}

All participants provided written informed consent prior to their involvement in the experiments. The study protocols were reviewed and approved by the respective ethics committee of the University of Marburg.

\subsection*{Consent for Publication}
The person shown in Figure~\ref{fig:1}A is an author of this article (F.P.B.) and gave written consent for the publication of the drawing, which was traced from a photograph taken during the study.

\subsection*{Funding Acknowledgment}
\label{sec:funding-acknowledgment}

This work was funded in part by the consortia grants from the German Research Foundation (DFG) SFB/TRR 393 (project grant no 521379614), by a research grant from the von Behring-Röntgen-Stiftung (No. 70 00038), by a research grant from the University Hospital of Gießen and Marburg (UKGM, No. 1/2024 MR), by ERA-NET NEURON JTC 2024 (BRAWO project, grant no. ER-2024-23684536) and by the Edda und Helmut Laich Stiftung. This work was further supported by the DYNAMIC center, which was funded by the LOEWE program of the Hessian Ministry of Science and Arts (Grant Number: LOEWE 1/16/519/03/09.001(0009)/98) and the Deutsche Forschungsgemeinschaft (German Research Foundation, DFG) under Germany's Excellence Strategy (EXC 3066/1 ``The Adaptive Mind'', Project No. 533717223).

\subsection*{Data and Code Availability}
\label{sec:data-and-code-availability}

Anonymized data and other materials used in this study can be made available to interested researchers upon request. The analysis code is openly available at \url{https://github.com/JoseAlanis/tavns-frequency-selection}.

\subsection*{Declaration of Generative AI and AI-Assisted Technologies in the Writing Process}
\label{sec:declaration-generative-ai}

During the preparation of this work, the authors used Claude Code (Anthropic; v2.1.322--2.1.356 with Claude Fable 5.2, Claude Opus 5.5 and Claude Opus 5.6) and OpenAI Codex (Codex CLI v0.156.1--0.173.0 with gpt-6-astra). The tools were used to help write, review and test the analysis and visualization code, including the code that generated the data figures, and to suggest and implement additional robustness checks. Claude Code was also used to propose formulations for passages of the main text, figure captions and supplementary material, based on the authors' notes, outlines and results, and to reword, restructure and shorten text. It was further used to check language, consistency and reported numbers. All proposed text was reviewed, edited and approved by the authors. The study design, the choice of analyses to report and the interpretation of the results were decided by the authors. The authors reviewed, ran and tested the code.

\subsection*{Conflict of Interest}
\label{sec:conflict-of-interest}
The authors have no financial or non-financial competing interests to declare.

\subsection*{Author contributions}

\textbf{Sarah Alizadeh}: Conceptualization, Methodology, Data Analysis, Visualization, Writing (original draft, review \& editing). \textbf{José C. García Alanis}: Conceptualization, Methodology, Project Administration, Data Analysis, Visualization, Writing (original draft, review \& editing). \textbf{Svenja J. Francke}: Participant Recruitment, Data Acquisition, Project Administration, Methodology, Writing (original draft, review \& editing). \textbf{Dorian Kock}: Participant Recruitment, Data Acquisition, Methodology, Writing (original draft, review \& editing). \textbf{Hamed Nili}: Data Analysis, Methodology, Writing (review \& editing). \textbf{Clara Nittel}: Conceptualization, Writing (review \& editing). \textbf{Alexander von L\"uhmann}: Methodology, Writing (review \& editing). \textbf{Ina Kluge}: Conceptualization, Writing (review \& editing). \textbf{Andreas Jansen}: Conceptualization, Writing (review \& editing). \textbf{Christoph Mulert}: Conceptualization, Writing (review \& editing). \textbf{Benjamin Straube}: Conceptualization, Writing (review \& editing). \textbf{Tilo Kircher}: Conceptualization, Writing (review \& editing). \textbf{Sharmili Edwin Thanarajah}: Conceptualization, Writing (review \& editing). \textbf{Hamidreza Jamalabadi}: Conceptualization, Methodology, Data Analysis, Supervision, Writing (original draft, review \& editing). \textbf{Felix P. Bernhard}: Conceptualization, Methodology, Supervision, Writing (original draft, review \& editing).

\bibliographystyle{vancouver-doi}
\bibliography{references}

\begin{thebibliography}{10}

\bibitem{Marx2023-vl}
Marx W, Penninx BWJH, Solmi M, Furukawa TA, Firth J, Carvalho AF, et~al.
\newblock Major depressive disorder.
\newblock Nat Rev Dis Primers. 2023;9(1):44.
\newblock \url{https://doi.org/10.1038/s41572-023-00454-1}.

\bibitem{Yan2024-pr}
Yan G, Zhang Y, Wang S, Yan Y, Liu M, Tian M, et~al.
\newblock Global, regional, and national temporal trend in burden of major depressive disorder from 1990 to 2019: An analysis of the global burden of disease study.
\newblock Psychiatry Res. 2024;337:115958.
\newblock \url{https://doi.org/10.1016/j.psychres.2024.115958}.

\bibitem{Greenberg2021-lc}
Greenberg PE, Fournier AA, Sisitsky T, Simes M, Berman R, Koenigsberg SH, et~al.
\newblock The economic burden of adults with major depressive disorder in the {United States} (2010 and 2018).
\newblock Pharmacoeconomics. 2021;39(6):653-65.
\newblock \url{https://doi.org/10.1007/s40273-021-01019-4}.

\bibitem{Malgaroli2021-lm}
Malgaroli M, Calderon A, Bonanno GA.
\newblock Networks of major depressive disorder: A systematic review.
\newblock Clin Psychol Rev. 2021;85:102000.
\newblock \url{https://doi.org/10.1016/j.cpr.2021.102000}.

\bibitem{Fried2015-mn}
Fried EI, Nesse RM.
\newblock Depression is not a consistent syndrome: An investigation of unique symptom patterns in the {STAR*D} study.
\newblock J Affect Disord. 2015;172:96-102.
\newblock \url{https://doi.org/10.1016/j.jad.2014.10.010}.

\bibitem{Milaneschi2020-to}
Milaneschi Y, Lamers F, Berk M, Penninx BWJH.
\newblock Depression heterogeneity and its biological underpinnings: Toward immunometabolic depression.
\newblock Biol Psychiatry. 2020;88(5):369-80.
\newblock \url{https://doi.org/10.1016/j.biopsych.2020.01.014}.

\bibitem{Teutenberg2025-co}
Teutenberg L, Stein F, Thomas-Odenthal F, Usemann P, Brosch K, Winter N, et~al.
\newblock Machine learning-based prediction of illness course in major depression: The relevance of risk factors.
\newblock J Affect Disord. 2025;374:513-22.
\newblock \url{https://doi.org/10.1016/j.jad.2025.01.060}.

\bibitem{Rush2006-kc}
Rush AJ, Trivedi MH, Wisniewski SR, Nierenberg AA, Stewart JW, Warden D, et~al.
\newblock Acute and longer-term outcomes in depressed outpatients requiring one or several treatment steps: a {STAR*D} report.
\newblock Am J Psychiatry. 2006;163(11):1905-17.
\newblock \url{https://doi.org/10.1176/ajp.2006.163.11.1905}.

\bibitem{Williams2017-hr}
Williams LM.
\newblock Defining biotypes for depression and anxiety based on large-scale circuit dysfunction: a theoretical review of the evidence and future directions for clinical translation.
\newblock Depress Anxiety. 2017;34(1):9-24.
\newblock \url{https://doi.org/10.1002/da.22556}.

\bibitem{Parente2024-jf}
Parente J, Gianlorenco AC, Rebello-Sanchez I, Kim M, Prati JM, Kim CK, et~al.
\newblock Neural, anti-inflammatory, and clinical effects of transauricular vagus nerve stimulation in major depressive disorder: A systematic review.
\newblock Int J Neuropsychopharmacol. 2024;27(3):pyad058.
\newblock \url{https://doi.org/10.1093/ijnp/pyad058}.

\bibitem{Sun2026-qr}
Sun J, Gao D, Zhang J, Liu H, Zhou Y, Ma C, et~al.
\newblock Transcutaneous auricular vagus nerve stimulation for major depressive disorder: current evidence and future research directions.
\newblock Front Psychiatry. 2026;17:1788611.
\newblock \url{https://doi.org/10.3389/fpsyt.2026.1788611}.

\bibitem{Farmer2020-zo}
Farmer AD, Strzelczyk A, Finisguerra A, Gourine AV, Gharabaghi A, Hasan A, et~al.
\newblock International consensus based review and recommendations for minimum reporting standards in research on transcutaneous vagus nerve stimulation (version 2020).
\newblock Front Hum Neurosci. 2020;14:568051.
\newblock \url{https://doi.org/10.3389/fnhum.2020.568051}.

\bibitem{Butt2020-bn}
Butt MF, Albusoda A, Farmer AD, Aziz Q.
\newblock The anatomical basis for transcutaneous auricular vagus nerve stimulation.
\newblock J Anat. 2020;236(4):588-611.
\newblock \url{https://doi.org/10.1111/joa.13122}.

\bibitem{Guerriero2021-pm}
Guerriero G, Wartenberg C, Bernhardsson S, Gunnarsson S, Ioannou M, Liljedahl SI, et~al.
\newblock Efficacy of transcutaneous vagus nerve stimulation as treatment for depression: A systematic review.
\newblock J Affect Disord Rep. 2021;6:100233.
\newblock \url{https://doi.org/10.1016/j.jadr.2021.100233}.

\bibitem{Tan2023-hn}
Tan C, Qiao M, Ma Y, Luo Y, Fang J, Yang Y.
\newblock The efficacy and safety of transcutaneous auricular vagus nerve stimulation in the treatment of depressive disorder: A systematic review and meta-analysis of randomized controlled trials.
\newblock J Affect Disord. 2023;337:37-49.
\newblock \url{https://doi.org/10.1016/j.jad.2023.05.048}.

\bibitem{Austelle2024-au}
Austelle CW, Cox SS, Wills KE, Badran BW.
\newblock Vagus nerve stimulation ({VNS}): recent advances and future directions.
\newblock Clin Auton Res. 2024;34(6):529-47.
\newblock \url{https://doi.org/10.1007/s10286-024-01065-w}.

\bibitem{Nemeroff2006-aa}
Nemeroff CB, Mayberg HS, Krahl SE, McNamara J, Frazer A, Henry TR, et~al.
\newblock {VNS} therapy in treatment-resistant depression: clinical evidence and putative neurobiological mechanisms.
\newblock Neuropsychopharmacology. 2006;31(7):1345-55.
\newblock \url{https://doi.org/10.1038/sj.npp.1301082}.

\bibitem{Teckentrup2021-oe}
Teckentrup V, Krylova M, Jamalabadi H, Neubert S, Neuser MP, Hartig R, et~al.
\newblock Brain signaling dynamics after vagus nerve stimulation.
\newblock Neuroimage. 2021;245:118679.
\newblock \url{https://doi.org/10.1016/j.neuroimage.2021.118679}.

\bibitem{Yakunina2017-gw}
Yakunina N, Kim SS, Nam EC.
\newblock Optimization of transcutaneous vagus nerve stimulation using functional {MRI}.
\newblock Neuromodulation. 2017;20(3):290-300.
\newblock \url{https://doi.org/10.1111/ner.12541}.

\bibitem{Fang2016-ou}
Fang J, Rong P, Hong Y, Fan Y, Liu J, Wang H, et~al.
\newblock Transcutaneous vagus nerve stimulation modulates default mode network in major depressive disorder.
\newblock Biol Psychiatry. 2016;79(4):266-73.
\newblock \url{https://doi.org/10.1016/j.biopsych.2015.03.025}.

\bibitem{Raichle2015-rx}
Raichle ME.
\newblock The brain's default mode network.
\newblock Annu Rev Neurosci. 2015;38(1):433-47.
\newblock \url{https://doi.org/10.1146/annurev-neuro-071013-014030}.

\bibitem{Buckner2008-ng}
Buckner RL, Andrews-Hanna JR, Schacter DL.
\newblock The brain's default network: anatomy, function, and relevance to disease.
\newblock Ann N Y Acad Sci. 2008;1124(1):1-38.
\newblock \url{https://doi.org/10.1196/annals.1440.011}.

\bibitem{Zhou2020-rq}
Zhou HX, Chen X, Shen YQ, Li L, Chen NX, Zhu ZC, et~al.
\newblock Rumination and the default mode network: Meta-analysis of brain imaging studies and implications for depression.
\newblock Neuroimage. 2020;206:116287.
\newblock \url{https://doi.org/10.1016/j.neuroimage.2019.116287}.

\bibitem{Chou2023-wm}
Chou T, Deckersbach T, Dougherty DD, Hooley JM.
\newblock The default mode network and rumination in individuals at risk for depression.
\newblock Soc Cogn Affect Neurosci. 2023;18(1):nsad032.
\newblock \url{https://doi.org/10.1093/scan/nsad032}.

\bibitem{Chen2022-qz}
Chen X, Lu B, Li HX, Li XY, Wang YW, Castellanos FX, et~al.
\newblock The {DIRECT} consortium and the {REST}-meta-{MDD} project: towards neuroimaging biomarkers of major depressive disorder.
\newblock Psychoradiology. 2022;2(1):32-42.
\newblock \url{https://doi.org/10.1093/psyrad/kkac005}.

\bibitem{Korgaonkar2020-er}
Korgaonkar MS, Goldstein-Piekarski AN, Fornito A, Williams LM.
\newblock Intrinsic connectomes are a predictive biomarker of remission in major depressive disorder.
\newblock Mol Psychiatry. 2020;25(7):1537-49.
\newblock \url{https://doi.org/10.1038/s41380-019-0574-2}.

\bibitem{Long2025-fu}
Long F, Chen Y, Zhang Q, Li Q, Wang Y, Wang Y, et~al.
\newblock Predicting treatment outcomes in major depressive disorder using brain magnetic resonance imaging: a meta-analysis.
\newblock Mol Psychiatry. 2025;30(3):825-37.
\newblock \url{https://doi.org/10.1038/s41380-024-02710-6}.

\bibitem{Kaiser2015-jw}
Kaiser RH, Andrews-Hanna JR, Wager TD, Pizzagalli DA.
\newblock Large-scale network dysfunction in major depressive disorder: A meta-analysis of resting-state functional connectivity.
\newblock JAMA Psychiatry. 2015;72(6):603-11.
\newblock \url{https://doi.org/10.1001/jamapsychiatry.2015.0071}.

\bibitem{Zhang2025-ag}
Zhang Z, Zhang Y, Wang H, Lei M, Jiang Y, Xiong D, et~al.
\newblock Resting-state network alterations in depression: a comprehensive meta-analysis of functional connectivity.
\newblock Psychol Med. 2025;55:e63.
\newblock \url{https://doi.org/10.1017/S0033291725000303}.

\bibitem{Tozzi2024-cq}
Tozzi L, Zhang X, Pines A, Olmsted AM, Zhai ES, Anene ET, et~al.
\newblock Personalized brain circuit scores identify clinically distinct biotypes in depression and anxiety.
\newblock Nat Med. 2024;30(7):2076-87.
\newblock \url{https://doi.org/10.1038/s41591-024-03057-9}.

\bibitem{Liang2020-gw}
Liang S, Deng W, Li X, Greenshaw AJ, Wang Q, Li M, et~al.
\newblock Biotypes of major depressive disorder: Neuroimaging evidence from resting-state default mode network patterns.
\newblock NeuroImage Clin. 2020;28:102514.
\newblock \url{https://doi.org/10.1016/j.nicl.2020.102514}.

\bibitem{Kong2018-kt}
Kong J, Fang J, Park J, Li S, Rong P.
\newblock Treating depression with transcutaneous auricular vagus nerve stimulation: State of the art and future perspectives.
\newblock Front Psychiatry. 2018;9:20.
\newblock \url{https://doi.org/10.3389/fpsyt.2018.00020}.

\bibitem{Lomarev2002-pq}
Lomarev M, Denslow S, Nahas Z, Chae JH, George MS, Bohning DE.
\newblock Vagus nerve stimulation ({VNS}) synchronized {BOLD} {fMRI} suggests that {VNS} in depressed adults has frequency/dose dependent effects.
\newblock J Psychiatr Res. 2002;36(4):219-27.
\newblock \url{https://doi.org/10.1016/s0022-3956(02)00013-4}.

\bibitem{Gianlorenco2022-cg}
Gianlorenco AC, de~Melo PS, Marduy A, Kim AY, Kim CK, Choi H, et~al.
\newblock Electroencephalographic patterns in {taVNS}: A systematic review.
\newblock Biomedicines. 2022;10(9):2208.
\newblock \url{https://doi.org/10.3390/biomedicines10092208}.

\bibitem{Ma2022-lf}
Ma Y, Wang Z, He J, Sun J, Guo C, Du Z, et~al.
\newblock Transcutaneous auricular vagus nerve immediate stimulation treatment for treatment-resistant depression: A functional magnetic resonance imaging study.
\newblock Front Neurol. 2022;13:931838.
\newblock \url{https://doi.org/10.3389/fneur.2022.931838}.

\bibitem{Kaniusas2019-xy}
Kaniusas E, Kampusch S, Tittgemeyer M, Panetsos F, Gines RF, Papa M, et~al.
\newblock Current directions in the auricular vagus nerve stimulation {I} - A physiological perspective.
\newblock Front Neurosci. 2019;13:854.
\newblock \url{https://doi.org/10.3389/fnins.2019.00854}.

\bibitem{Sclocco2020-sd}
Sclocco R, Garcia RG, Kettner NW, Fisher HP, Isenburg K, Makarovsky M, et~al.
\newblock Stimulus frequency modulates brainstem response to respiratory-gated transcutaneous auricular vagus nerve stimulation.
\newblock Brain Stimul. 2020;13(4):970-8.
\newblock \url{https://doi.org/10.1016/j.brs.2020.03.011}.

\bibitem{Atanackov2025-up}
Atanackov P, Peterlin J, Derlink M, Kovačič U, Kejžar N, Bajrović FF.
\newblock The acute effects of varying frequency and pulse width of transcutaneous auricular vagus nerve stimulation on heart rate variability in healthy adults: A randomized crossover controlled trial.
\newblock Biomedicines. 2025;13(3):700.
\newblock \url{https://doi.org/10.3390/biomedicines13030700}.

\bibitem{Chao2021-gx}
Chao J, Zheng S, Wu H, Wang D, Zhang X, Peng H, et~al.
\newblock {fNIRS} evidence for distinguishing patients with major depression and healthy controls.
\newblock IEEE Trans Neural Syst Rehabil Eng. 2021;29:2211-21.
\newblock \url{https://doi.org/10.1109/TNSRE.2021.3115266}.

\bibitem{Ho2020-ws}
Ho CSH, Lim LJH, Lim AQ, Chan NHC, Tan RS, Lee SH, et~al.
\newblock Diagnostic and predictive applications of functional near-infrared spectroscopy for major depressive disorder: A systematic review.
\newblock Front Psychiatry. 2020;11:378.
\newblock \url{https://doi.org/10.3389/fpsyt.2020.00378}.

\bibitem{Pinti2020-mx}
Pinti P, Tachtsidis I, Hamilton A, Hirsch J, Aichelburg C, Gilbert S, et~al.
\newblock The present and future use of functional near-infrared spectroscopy ({fNIRS}) for cognitive neuroscience.
\newblock Ann N Y Acad Sci. 2020;1464(1):5-29.
\newblock \url{https://doi.org/10.1111/nyas.13948}.

\bibitem{Francke2026-za}
Francke SJ, Alizadeh S, García~Alanis JC, Kock D, Hermann J, Kastl M, et~al.
\newblock Functional near-infrared spectroscopy-guided frequency mapping of auricular vagus nerve stimulation in depression.
\newblock J Vis Exp. 2026;(235).
\newblock \url{https://doi.org/10.3791/70136}.

\bibitem{Tian2020-ao}
Tian S, Zhang S, Mo Z, Chattun MR, Wang Q, Wang L, et~al.
\newblock Antidepressants normalize brain flexibility associated with multi-dimensional symptoms in major depressive patients.
\newblock Prog Neuropsychopharmacol Biol Psychiatry. 2020;100:109866.
\newblock \url{https://doi.org/10.1016/j.pnpbp.2020.109866}.

\bibitem{Zimmerman2013-wj}
Zimmerman M, Martinez JH, Young D, Chelminski I, Dalrymple K.
\newblock Severity classification on the {Hamilton Depression Rating Scale}.
\newblock J Affect Disord. 2013;150(2):384-8.
\newblock \url{https://doi.org/10.1016/j.jad.2013.04.028}.

\bibitem{Beesdo-Baum2019-zs}
Beesdo-Baum K, Zaudig M, Wittchen HU, editors.
\newblock {SCID-5-CV: Strukturiertes Klinisches Interview für DSM-5-Störungen – Klinische Version} [Structured clinical interview for DSM-5 disorders—clinician version].
\newblock Göttingen, Germany: Hogrefe Verlag; 2019.

\bibitem{Hamilton1960-lz}
Hamilton M.
\newblock A rating scale for depression.
\newblock J Neurol Neurosurg Psychiatry. 1960;23(1):56-62.
\newblock \url{https://doi.org/10.1136/jnnp.23.1.56}.

\bibitem{Beck1996-vy}
Beck AT, Steer RA, Brown G. Manual for the Beck depression inventory–II. San Antonio, TX: Harcourt Assessment Inc; 1996.

\bibitem{Hamilton1959-jw}
Hamilton M.
\newblock The assessment of anxiety states by rating.
\newblock Br J Med Psychol. 1959;32(1):50-5.
\newblock \url{https://doi.org/10.1111/j.2044-8341.1959.tb00467.x}.

\bibitem{Buysse1989-ga}
Buysse DJ, Reynolds CF 3rd, Monk TH, Berman SR, Kupfer DJ.
\newblock The {Pittsburgh Sleep Quality Index}: a new instrument for psychiatric practice and research.
\newblock Psychiatry Res. 1989;28(2):193-213.
\newblock \url{https://doi.org/10.1016/0165-1781(89)90047-4}.

\bibitem{Geng2017-hg}
Geng S, Liu X, Biswal BB, Niu H.
\newblock Effect of resting-state {fNIRS} scanning duration on functional brain connectivity and graph theory metrics of brain network.
\newblock Front Neurosci. 2017;11:392.
\newblock \url{https://doi.org/10.3389/fnins.2017.00392}.

\bibitem{Yucel2021-ia}
Yücel MA, von Lühmann A, Scholkmann F, Gervain J, Dan I, Ayaz H, et~al.
\newblock Best practices for {fNIRS} publications.
\newblock Neurophotonics. 2021;8(1):012101.
\newblock \url{https://doi.org/10.1117/1.NPh.8.1.012101}.

\bibitem{Zimeo-Morais2018-og}
Zimeo~Morais GA, Balardin JB, Sato JR.
\newblock {fNIRS} Optodes' Location Decider ({fOLD}): a toolbox for probe arrangement guided by brain regions-of-interest.
\newblock Sci Rep. 2018;8(1):3341.
\newblock \url{https://doi.org/10.1038/s41598-018-21716-z}.

\bibitem{Tzourio-Mazoyer2002-cu}
Tzourio-Mazoyer N, Landeau B, Papathanassiou D, Crivello F, Etard O, Delcroix N, et~al.
\newblock Automated anatomical labeling of activations in {SPM} using a macroscopic anatomical parcellation of the {MNI} {MRI} single-subject brain.
\newblock Neuroimage. 2002;15(1):273-89.
\newblock \url{https://doi.org/10.1006/nimg.2001.0978}.

\bibitem{Santosa2018-qb}
Santosa H, Zhai X, Fishburn F, Huppert T.
\newblock The {NIRS} Brain {AnalyzIR} toolbox.
\newblock Algorithms. 2018;11(5):73.
\newblock \url{https://doi.org/10.3390/a11050073}.

\bibitem{Hernandez2020-ao}
Montero~Hernandez S, Pollonini L.
\newblock {NIRSplot}: A tool for quality assessment of {fNIRS} scans.
\newblock In: Biophotonics Congress: Biomedical Optics 2020 (Translational, Microscopy, OCT, OTS, BRAIN). Washington, D.C.: Optica Publishing Group; 2020. \url{https://doi.org/10.1364/brain.2020.bm2c.5}.

\bibitem{Pollonini2014-cd}
Pollonini L, Olds C, Abaya H, Bortfeld H, Beauchamp MS, Oghalai JS.
\newblock Auditory cortex activation to natural speech and simulated cochlear implant speech measured with functional near-infrared spectroscopy.
\newblock Hear Res. 2014;309(C):84-93.
\newblock \url{https://doi.org/10.1016/j.heares.2013.11.007}.

\bibitem{Pollonini2016-xu}
Pollonini L, Bortfeld H, Oghalai JS.
\newblock {PHOEBE}: a method for real time mapping of optodes-scalp coupling in functional near-infrared spectroscopy.
\newblock Biomed Opt Express. 2016;7(12):5104-19.
\newblock \url{https://doi.org/10.1364/BOE.7.005104}.

\bibitem{Scholkmann2014-tp}
Scholkmann F, Kleiser S, Metz AJ, Zimmermann R, Mata~Pavia J, Wolf U, et~al.
\newblock A review on continuous wave functional near-infrared spectroscopy and imaging instrumentation and methodology.
\newblock Neuroimage. 2014;85 Pt 1:6-27.
\newblock \url{https://doi.org/10.1016/j.neuroimage.2013.05.004}.

\bibitem{Fishburn2019-py}
Fishburn FA, Ludlum RS, Vaidya CJ, Medvedev AV.
\newblock Temporal Derivative Distribution Repair ({TDDR}): A motion correction method for {fNIRS}.
\newblock Neuroimage. 2019;184:171-9.
\newblock \url{https://doi.org/10.1016/j.neuroimage.2018.09.025}.

\bibitem{Molavi2012-ak}
Molavi B, Dumont GA.
\newblock Wavelet-based motion artifact removal for functional near-infrared spectroscopy.
\newblock Physiol Meas. 2012;33(2):259-70.
\newblock \url{https://doi.org/10.1088/0967-3334/33/2/259}.

\bibitem{Delpy1988-bl}
Delpy DT, Cope M, van~der Zee P, Arridge S, Wray S, Wyatt J.
\newblock Estimation of optical pathlength through tissue from direct time of flight measurement.
\newblock Phys Med Biol. 1988;33(12):1433-42.
\newblock \url{https://doi.org/10.1088/0031-9155/33/12/008}.

\bibitem{Middell2026-rh}
Middell E, Carlton L, Moradi S, Codina T, Fischer T, Cutler J, et~al.
\newblock Cedalion Tutorial: A {Python}-based framework for comprehensive analysis of multimodal {fNIRS} \& {DOT} from the lab to the everyday world.
\newblock arXiv. 2026.
\newblock \url{https://doi.org/10.48550/arXiv.2601.05923}.

\bibitem{Fang2009-uk}
Fang Q, Boas DA.
\newblock {Monte Carlo} simulation of photon migration in {3D} turbid media accelerated by graphics processing units.
\newblock Opt Express. 2009;17(22):20178-90.
\newblock \url{https://doi.org/10.1364/OE.17.020178}.

\bibitem{Schaefer2018-uj}
Schaefer A, Kong R, Gordon EM, Laumann TO, Zuo XN, Holmes AJ, et~al.
\newblock Local-global parcellation of the human cerebral cortex from intrinsic functional connectivity {MRI}.
\newblock Cereb Cortex. 2018;28(9):3095-114.
\newblock \url{https://doi.org/10.1093/cercor/bhx179}.

\bibitem{Yeo2011-tg}
Yeo BTT, Krienen FM, Sepulcre J, Sabuncu MR, Lashkari D, Hollinshead M, et~al.
\newblock The organization of the human cerebral cortex estimated by intrinsic functional connectivity.
\newblock J Neurophysiol. 2011;106(3):1125-65.
\newblock \url{https://doi.org/10.1152/jn.00338.2011}.

\bibitem{Shevlyakov2011-tp}
Shevlyakov G, Smirnov P.
\newblock Robust Estimation of the Correlation Coefficient: An Attempt of Survey.
\newblock Austrian J Stat. 2011;40(1\&2):147-56.

\bibitem{Andrews-Hanna2014-xa}
Andrews-Hanna JR, Smallwood J, Spreng RN.
\newblock The default network and self-generated thought: component processes, dynamic control, and clinical relevance: The brain's default network.
\newblock Ann N Y Acad Sci. 2014;1316(1):29-52.
\newblock \url{https://doi.org/10.1111/nyas.12360}.

\bibitem{Berman2011-jb}
Berman MG, Peltier S, Nee DE, Kross E, Deldin PJ, Jonides J.
\newblock Depression, rumination and the default network.
\newblock Soc Cogn Affect Neurosci. 2011;6(5):548-55.
\newblock \url{https://doi.org/10.1093/scan/nsq080}.

\bibitem{Hamilton2015-ki}
Hamilton JP, Farmer M, Fogelman P, Gotlib IH.
\newblock Depressive rumination, the default-mode network, and the dark matter of clinical neuroscience.
\newblock Biol Psychiatry. 2015;78(4):224-30.
\newblock \url{https://doi.org/10.1016/j.biopsych.2015.02.020}.

\bibitem{Jacob2020-yq}
Jacob Y, Morris LS, Huang KH, Schneider M, Rutter S, Verma G, et~al.
\newblock Neural correlates of rumination in major depressive disorder: A brain network analysis.
\newblock NeuroImage Clin. 2020;25:102142.
\newblock \url{https://doi.org/10.1016/j.nicl.2019.102142}.

\bibitem{Badran2018-va}
Badran BW, Mithoefer OJ, Summer CE, LaBate NT, Glusman CE, Badran AW, et~al.
\newblock Short trains of transcutaneous auricular vagus nerve stimulation ({taVNS}) have parameter-specific effects on heart rate.
\newblock Brain Stimul. 2018;11(4):699-708.
\newblock \url{https://doi.org/10.1016/j.brs.2018.04.004}.

\bibitem{Jung2025-fn}
Jung E, An J.
\newblock {EFRM}: A Multimodal {EEG}-{fNIRS} Representation-learning Model for few-shot brain-signal classification.
\newblock Comput Biol Med. 2025;199:111292.
\newblock \url{https://doi.org/10.1016/j.compbiomed.2025.111292}.

\bibitem{Posso-Murillo2026-bt}
Posso-Murillo S.
\newblock Towards {fNIRS} foundation models: A curated corpus of 67 public datasets with channel positions in {MNI} space.
\newblock arXiv. 2026.
\newblock \url{https://doi.org/10.48550/arXiv.2610.40277}.

\bibitem{Shahdadian2022-cx}
Shahdadian S, Wang X, Kang S, Carter C, Chaudhari A, Liu H.
\newblock Prefrontal cortical connectivity and coupling of infraslow oscillation in the resting human brain: a 2-channel broadband {NIRS} study.
\newblock Cereb Cortex Commun. 2022;3(3):tgac033.
\newblock \url{https://doi.org/10.1093/texcom/tgac033}.

\end{thebibliography}

\ifdefined\nosupplement\else
  \ifdefined\standalonesupplement\else\clearpage\section*{Supplementary Material}\fi
\renewcommand{\thetable}{S\arabic{table}}
\renewcommand{\thefigure}{S\arabic{figure}}
\setcounter{table}{0}
\setcounter{figure}{0}

\subsection*{Supplementary Tables}

\begin{table}[H]
\centering
\small
\begin{threeparttable}
\caption{Demographic and clinical characteristics of the analyzed sample, full descriptives.}
\label{tab:S1}
\begin{tabular}{lcccc}
\toprule
& MDD (n = 19) & HC (n = 19) & Statistic & $p$ \\
\midrule
Age, years & 32.7 $\pm$ 8.7 & 35.9 $\pm$ 14.2 & $t(29.9) = -0.83$ & 0.416 \\
\quad median [IQR] & 33 [28, 38] & 31 [25, 45] &  &  \\
\quad range & 21--56 & 22--63 &  &  \\
Female, n (\%) & 7 (37\%) & 7 (37\%) &  &  \\
HAMD-24 & 18.6 $\pm$ 6.0 & 0.5 $\pm$ 1.0 & $U = 361$ & $<$ 0.001 \\
\quad median [IQR] & 18 [16, 21] & 0 [0, 0] &  &  \\
\quad range & 7--29 & 0--4 &  &  \\
HAMD-17 & 13.7 $\pm$ 4.9 & 0.4 $\pm$ 1.0 & $U = 361$ & $<$ 0.001 \\
\quad median [IQR] & 13 [11, 16] & 0 [0, 0] &  &  \\
\quad range & 6--23 & 0--4 &  &  \\
BDI-II & 27.2 $\pm$ 10.6 & 0.7 $\pm$ 1.2 & $U = 361$ & $<$ 0.001 \\
\quad median [IQR] & 28 [20, 35] & 0 [0, 1] &  &  \\
\quad range & 9--45 & 0--5 &  &  \\
HAMA & 13.6 $\pm$ 4.9 & 0.3 $\pm$ 0.7 & $U = 361$ & $<$ 0.001 \\
\quad median [IQR] & 13 [10, 16] & 0 [0, 0] &  &  \\
\quad range & 8--28 & 0--3 &  &  \\
PSQI & 11.1 $\pm$ 3.6 & 2.3 $\pm$ 2.3 & $U = 352$ & $<$ 0.001 \\
\quad median [IQR] & 13 [8, 14] & 2 [0, 3] &  &  \\
\quad range & 4--15 & 0--9 &  &  \\
\bottomrule
\end{tabular}
\begin{tablenotes}[flushleft]
\footnotesize
\item \textit{Note.} Values are mean $\pm$ SD, median [interquartile range] and range unless stated otherwise. MDD = major depressive disorder; HC = healthy controls; HAMD-24/HAMD-17 = Hamilton Depression Rating Scale, 24- and 17-item versions (HAMD-17 computed as the sum of items 1--17 of the HAMD-24); BDI-II = Beck Depression Inventory-II; HAMA = Hamilton Anxiety Rating Scale; PSQI = Pittsburgh Sleep Quality Index. Age was compared with Welch's $t$-test and questionnaire scores with two-sided Mann--Whitney $U$ tests.
\end{tablenotes}
\end{threeparttable}
\end{table}

\begin{table}[H]
\centering
\small
\begin{threeparttable}
\caption{Demographic and clinical characteristics of the recruited sample.}
\label{tab:S2}
\begin{tabular}{lcccc}
\toprule
& MDD (n = 29) & HC (n = 27) & Statistic & $p$ \\
\midrule
Age, years & 30.2 $\pm$ 8.6 & 32.9 $\pm$ 12.8 & $t(45.7) = -0.88$ & 0.386 \\
\quad median [IQR] & 28 [23, 35] & 27 [24, 34] &  &  \\
\quad range & 19--56 & 21--63 &  &  \\
Female, n (\%) & 10 (38\%) & 8 (30\%) &  &  \\
HAMD-24 & 18.3 $\pm$ 8.6 & 0.5 $\pm$ 1.0 & $U = 656$ & $<$ 0.001 \\
\quad median [IQR] & 18 [14, 27] & 0 [0, 0] &  &  \\
\quad range & 0--33 & 0--4 &  &  \\
HAMD-17 & 13.4 $\pm$ 6.2 & 0.4 $\pm$ 0.9 & $U = 657$ & $<$ 0.001 \\
\quad median [IQR] & 13 [10, 20] & 0 [0, 0] &  &  \\
\quad range & 0--23 & 0--4 &  &  \\
BDI-II & 26.6 $\pm$ 12.7 & 0.6 $\pm$ 1.1 & $U = 683$ & $<$ 0.001 \\
\quad median [IQR] & 28 [18, 38] & 0 [0, 1] &  &  \\
\quad range & 0--45 & 0--5 &  &  \\
HAMA & 13.6 $\pm$ 7.0 & 0.2 $\pm$ 0.6 & $U = 659$ & $<$ 0.001 \\
\quad median [IQR] & 13 [9, 16] & 0 [0, 0] &  &  \\
\quad range & 0--29 & 0--3 &  &  \\
PSQI & 10.7 $\pm$ 4.2 & 1.6 $\pm$ 2.1 & $U = 680$ & $<$ 0.001 \\
\quad median [IQR] & 12 [7, 14] & 1 [0, 2] &  &  \\
\quad range & 2--18 & 0--9 &  &  \\
\bottomrule
\end{tabular}
\begin{tablenotes}[flushleft]
\footnotesize
\item \textit{Note.} Values are mean $\pm$ SD, median [interquartile range] and range unless stated otherwise. MDD = major depressive disorder; HC = healthy controls; HAMD-24/HAMD-17 = Hamilton Depression Rating Scale, 24- and 17-item versions (HAMD-17 computed as the sum of items 1--17 of the HAMD-24); BDI-II = Beck Depression Inventory-II; HAMA = Hamilton Anxiety Rating Scale; PSQI = Pittsburgh Sleep Quality Index. Age was compared with Welch's $t$-test and questionnaire scores with two-sided Mann--Whitney $U$ tests. Recruited sample: all enrolled participants (MDD n = 29, HC n = 27). Of these, 25 MDD and 24 HC completed the fNIRS session (MDD: one withdrew before assessment, two could not be included because of problems with fitting the optode cap, one was on current antidepressant medication; HC: three recordings from the initial phase were discarded because of an incorrect optode setup), 23 MDD and 24 HC were eligible for analysis (two MDD-route participants had a previous depressive disorder but no current episode at assessment), and 19 per group passed fNIRS quality control (4 MDD and 5 HC excluded) and form the analyzed sample. Neurological conditions and other medication were recorded but were not exclusion criteria. Age was not available for 3 MDD participants; sex was not available for 3 MDD participants; HAMD-24 was not available for 4 MDD participants; HAMD-17 was not available for 4 MDD participants; BDI-II was not available for 3 MDD participants; HAMA was not available for 4 MDD participants; PSQI was not available for 3 MDD participants. Statistics use the available data.
\end{tablenotes}
\end{threeparttable}
\end{table}

\begin{table}[H]
\centering
\small
\caption{\textbf{Robustness of the baseline association to the sample, the analysis approach, the handling of slow fluctuations and the chromophore.} Spearman $\rho$ between baseline FC-pattern distance and symptom severity, with 95\% bootstrap intervals that resample both groups and rebuild the HC template in each draw (10,000 draws), and nominal two-sided permutation p values (10,000 permutations; the primary-analysis p values differ from those in the main text only by Monte Carlo variation between independent permutation streams). Each row changes one element of the primary analysis, except the alternative pipeline, which differs in several steps and is analyzed on its own cohort.}
\label{tab:S3}
\resizebox{\textwidth}{!}{%
\begin{tabular}{p{7.4cm}ccccc}
\toprule
Analysis & n (HC/MDD) & HAMD-17 $\rho$ [95\% CI] & p & HAMD-24 $\rho$ [95\% CI] & p \\
\midrule
Primary analysis & 19/19 & 0.58 [-0.01, 0.86] & 0.010 & 0.59 [0.04, 0.88] & 0.010 \\
\midrule
Participant with the sparsest posterior coverage excluded & 19/18 & 0.59 [0.00, 0.85] & 0.013 & 0.60 [0.06, 0.89] & 0.007 \\
Participant without a usable short-separation channel included (extracerebral regressors only) & 19/20 & 0.63 [0.10, 0.86] & 0.003 & 0.65 [0.13, 0.90] & 0.003 \\
Block rule relaxed to 45 good long channels (one further control included) & 20/19 & 0.55 [-0.13, 0.84] & 0.016 & 0.55 [-0.08, 0.87] & 0.016 \\
Without the extracerebral regressors (short-separation regression only) & 19/19 & 0.50 [0.05, 0.81] & 0.028 & 0.55 [0.08, 0.83] & 0.018 \\
Different atlas (AAL channel weights), more conservative SCI ($\geq$ 0.8), regression on region time series & 19/19 & 0.49 [0.02, 0.84] & 0.033 & 0.56 [0.08, 0.83] & 0.014 \\
\midrule
Explicit high-pass filter (0.04 Hz, zero-phase 3rd-order Butterworth) in place of the wavelet scaling removal & 19/19 & 0.64 [0.11, 0.86] & 0.004 & 0.61 [0.10, 0.86] & 0.006 \\
Explicit high-pass filter (0.01 Hz) in place of the wavelet scaling removal & 19/19 & 0.34 [-0.34, 0.79] & 0.157 & 0.35 [-0.29, 0.79] & 0.141 \\
Wavelet scaling coefficients kept (slow fluctuations not removed) & 19/19 & -0.08 [-0.63, 0.50] & 0.758 & -0.20 [-0.69, 0.42] & 0.406 \\
\midrule
Deoxygenated hemoglobin (HbR) in place of HbO & 19/19 & -0.08 [-0.59, 0.54] & 0.747 & -0.19 [-0.65, 0.49] & 0.426 \\
Total hemoglobin (HbT = HbO + HbR, formed before the regression) in place of HbO & 19/19 & 0.34 [-0.25, 0.76] & 0.151 & 0.41 [-0.15, 0.79] & 0.080 \\
\bottomrule
\end{tabular}}
\end{table}

\subsection*{Supplementary Methods}

\paragraph{MDS visualization of baseline FC-pattern geometry.}
To provide an intuitive visualization of the primary six-edge FC-pattern distance, classical multidimensional scaling (MDS) was applied to the pairwise correlation-distance matrix (1 $-$ Pearson r) among all MDD participants at baseline together with the HC baseline template. The HC template was translated to the origin for visualization. MDS dimensions 1 and 2 accounted for 65.3\% and 29.9\% of the variance associated with positive eigenvalues, respectively. This two-dimensional representation was used for visualization only; all inferential analyses in the main manuscript were performed in the original six-edge FC space.

\paragraph{Montage sensitivity on the cortex.}
The forward model of Section~\ref{sec:dmn-connectivity} (Cedalion, ICBM152 head model, Monte Carlo eXtreme with $10^{8}$ photons per optode, template optode positions registered to the head) gives the sensitivity of every channel to every vertex of the pial surface. Supplementary Fig.~\ref{fig:S3} shows the absolute sensitivity at 760 nm summed over the 89 long-separation channels, on a logarithmic scale relative to its maximum, and the node assignment of the primary analysis: each vertex is colored by the node whose assigned channels (long channels with a weight of at least 1\%) have the largest summed sensitivity at that vertex, where that sum exceeds 2\% of the overall maximum. The maps are rendered on the surface the model was computed on, in the views of Fig.~\ref{fig:1}B.

\paragraph{Sensitivity variants of the baseline association.}
Each variant changed one element of the primary analysis. Sample: exclusion of the participant with the sparsest posterior coverage; inclusion of the participant without a usable short-separation channel, with the extracerebral channels as the only regressors; relaxation of the block rule to 45 good long channels, which admits one further control. Nuisance model: without the extracerebral regressors. Slow fluctuations: the wavelet scaling removal replaced by an explicit zero-phase third-order Butterworth high-pass filter at 0.04 Hz or at 0.01 Hz applied before the regression, or omitted so that the slow fluctuations were kept. Chromophore: HbR, and HbT formed as HbO + HbR before the regression, each with its own nuisance fit. The alternative pipeline used channel weights for sixteen regions of the AAL atlas, a channel criterion of SCI $\geq$ 0.8 with 70\% good windows and short-channel regression applied to the region time series, and was analyzed on its own cohort. For every variant the Spearman correlation with symptom severity is reported with its template-rebuilding bootstrap interval and a nominal permutation p value (Supplementary Table~\ref{tab:S3}); paired bootstrap differences against the primary analysis use the same draws.

\paragraph{HbO--HbR coupling diagnostic.}
To characterize the residual signal, the Pearson correlation between the HbO and HbR signals of each node, of the short-separation channels, of the extracerebral regressor channels and of the held-out control channels (P9, P10) was computed on the retained samples of every block before and after the regression, averaged within participants and summarized as the median over participants with a 95\% bootstrap interval (2,000 draws).

\paragraph{Other networks covered by the montage.}
Beyond the primary four-node analysis, an exploratory analysis asked whether the baseline severity association is particular to the DMN pattern by computing the same within-network measure for the other networks the montage covers. With the same forward-model weights, every long channel was assigned exclusively to the region of the seven-network parcellation \citep{Yeo2011-tg,Schaefer2018-uj} on which it had the largest summed weight (network $\times$ region, with sub-networks and hemispheres pooled, as for the four DMN nodes) and dropped below 1\%. A region entered a network\textquotesingle s node set when it had at least two channels and at least two retained channels in all seven blocks in at least 80\% of the participants, and a network needed at least three such regions for a pattern. This gave four regions for the default network (dorsal prefrontal, medial prefrontal, inferior parietal and temporal; unlike the primary four nodes, this set keeps the two prefrontal regions apart and has no posterior medial dPPC node), four for the control network (two lateral prefrontal regions, a two-channel lateral prefrontal region and a temporal region), three for the dorsal attention network (superior parietal, postcentral and temporo-occipital) and three for the somatomotor network (central and two small lateral regions); the visual and salience/ventral attention networks are covered at one region each and have no within-network edge. Node time courses, robust correlations, the HC baseline template, the correlation distance and the Spearman correlation with HAMD-17 were computed as in the primary analysis (Sections~\ref{sec:dmn-connectivity} and~\ref{sec:healthy-control-dmn-template-and-fc-pattern-distance}), with fixed-template and template-rebuilding bootstrap intervals, on the participants who had every node of the set at baseline (Supplementary Fig.~\ref{fig:S6}). The analysis was defined after the primary result was known; the four non-primary patterns form an exploratory family whose p values were corrected by a maximum-statistic permutation procedure (one common permutation of the severity scores across the four patterns). It provides context and is not confirmatory.

\paragraph{Candidate frequency versus sham.}
For each MDD participant, the candidate frequency was defined as the active frequency with the smallest primary FC-pattern distance to the HC template. The sham distance minus the distance at the candidate frequency expresses the observed participant-level advantage, such that positive values indicate that the candidate frequency was closer to the HC template. A conventional two-sided Wilcoxon signed-rank test is reported descriptively but is unadjusted for the statistical advantage of selecting the minimum of four active conditions. To account for this best-of-four selection, a 100,000-iteration permutation procedure randomly reassigned the five observed within-participant condition values to one sham label and four active labels, selected the minimum of the four permuted active values and recomputed the group median advantage over sham. The selection-adjusted p value is (b + 1)/(100,000 + 1), where b is the number of null median advantages at least as large as the observed median. This procedure addresses best-of-four selection but not the fixed experimental order in which sham was always administered before the active conditions.

\paragraph{Post hoc checks of the candidate-frequency selection.}
Two checks were added after the primary analyses. First, a split-half analysis divided the retained samples of every block into their first and second half; the robust correlations, the six-edge pattern and the correlation distance to the primary HC template (leave-one-out for controls) were computed on each half, and the candidate frequency was selected on each half separately. Agreement between halves was summarized as the number of participants with the same candidate frequency (binomial test against a chance rate of one in four), the within-participant Spearman correlation of the four active distances between halves, the distance on the second half of the candidate frequency selected on the first half relative to the median of the four conditions, and the Spearman correlation of the baseline distance across participants between halves. The halves also allow evaluation of first-half candidate-frequency selection using second-half distances: the candidate frequency chosen on the first half was evaluated on the second half, and the median over participants of its advantage over sham on the second half was compared with the distribution obtained when one of the four active frequencies is drawn at random for each participant (20,000 draws; p = (b + 1)/(20,000 + 1), where b is the number of draws with a median advantage at least as large as the observed one); the same comparison was made against the baseline block. Halves of the same block share the participant\textquotesingle s state and any slow drift, so this is a within-session consistency check, not a test--retest across sessions. Adjacent halves are also linked by the temporal autocorrelation of the signal at the split. The split-half analysis was therefore repeated with 20, 40 or 60 s of the retained samples left out around the midpoint of every block (half of the gap on each side), and the autocorrelation of the node time courses was computed at these lags. Second, the selection-adjusted test was repeated for the healthy controls, each assessed against the mean baseline pattern of the other 18 controls (Supplementary Fig.~\ref{fig:S5}), with the same 100,000-iteration procedure, and a Friedman test over the four active distances assessed, in each group, whether any frequency was closer to the reference at the group level.

\paragraph{Stimulation intensity.}
Current was calibrated per participant and frequency to the same percept, so across a participant\textquotesingle s active blocks current and frequency are confounded by design; only within-participant and within-frequency questions were asked. (1) The repeated-measures correlation (participant-centered Pearson correlation across the four active blocks) between the change in FC-pattern distance from baseline and either the current or the charge per second (current $\times$ 300 $\mu$s $\times$ frequency), per group, with bootstrap intervals over participants (10,000 draws). (2) Whether the candidate frequency coincides with the participant\textquotesingle s highest or lowest current more often than a random choice of block (10,000 permutations). (3) The difference in calibrated current between MDD and HC per frequency (median difference with bootstrap interval, nominal Mann--Whitney test). Distances used the fixed references of the end-of-session analysis (MDD: full HC template; HC: template of the other controls).

\paragraph{End-of-session change in both groups.}
To describe the change from baseline to the final rest, which followed the sham and all four active blocks, we tested whether the mean within-participant change in FC-pattern distance differed between the groups. To prevent a control from being compared with a reference that contains its own data, each HC participant was assessed against the mean baseline pattern of the other 18 HC, and each MDD participant against the full 19-HC template. The reference was held fixed across all conditions within a participant. The contrast was defined as the difference in mean paired change, MDD minus HC, with a 95\% percentile bootstrap interval from 10,000 participant-level resamples drawn independently within each group, in which the references are rebuilt from the same resampled HC pool for both groups. No permutation test of the change scores is reported, because a permutation of group labels also exchanges the participants that form the reference and therefore tests a different hypothesis. As sensitivity analyses the MDD distances were averaged over the 19 leave-one-HC-out references, so that both groups were assessed against references of the same size, and the cosine distance, which is invariant to scaling but not to common shifts of the edges, was analyzed with the same procedure.

\subsection*{Supplementary Results}

\paragraph{Robustness of the baseline association.}
The baseline association was similar when participants at the margins of the quality criteria were excluded or included, when the extracerebral regressors were omitted, and in the alternative pipeline with AAL-based channel weights, a more conservative SCI threshold and regression on the region time series, analyzed on its own cohort (HAMD-17 $\rho$ between 0.49 and 0.63 across these variants; Supplementary Table~\ref{tab:S3}). The association with the HAMD-24 total was of the same size as with HAMD-17 ($\rho$ = 0.59, p = 0.009; 95\% intervals [0.09, 0.89] with the template fixed and [0.04, 0.88] with the template rebuilt), and Supplementary Table~\ref{tab:S3} reports both scales for every variant. Admitting one further control with sparse posterior coverage did not narrow the interval of the association but widened it. The association required the removal of very slow signal fluctuations: replacing the wavelet scaling removal by an explicit 0.04 Hz high-pass filter reproduced it (HAMD-17 $\rho$ = 0.64 [0.11, 0.86]), a 0.01 Hz filter weakened it (0.34 [$-$0.34, 0.79]), and leaving these fluctuations in the signal removed it ($-$0.08 [$-$0.63, 0.50]). It was not clearly reproduced in the other chromophores: with HbR the correlation was $-$0.08 (HAMD-17; interval [$-$0.59, 0.54]) and with HbT 0.34 ([$-$0.25, 0.76]), although the paired differences from HbO had wide intervals (HbR minus HbO $-$0.66 [$-$1.18, 0.07]; HbT minus HbO $-$0.25 [$-$0.60, 0.18]) and do not establish a difference between chromophores. Before the regression, HbO and HbR were positively correlated at every node (median Pearson r across participants 0.41 to 0.73), at the short-separation channels (0.48) and at the extracerebral channels (0.53 to 0.70). After the regression, the coupling was near zero at the mPFC ($-$0.04 [$-$0.14, 0.07]) but remained positive at the IPL (0.30 [0.18, 0.41]), dPPC (0.44 [0.37, 0.55]) and LTC (0.28 [0.14, 0.38]), comparable to the held-out control channels at P9 and P10 (0.39 [0.29, 0.47] and 0.50 [0.33, 0.61]). A cortical hemodynamic response typically produces anticorrelated HbO and HbR, so a systemic contribution to the network measure cannot be excluded, although this descriptive diagnostic cannot by itself separate neural from systemic sources, and HbR carried only 1--10\% of the HbO variance, which also limits the interpretation of its null association.

\paragraph{Other networks covered by the montage.}
Among the within-network patterns, only the primary four-node DMN measure was associated with symptom severity (Supplementary Fig.~\ref{fig:S6}). The pattern of the four default-network regions, which keeps the dorsal and medial prefrontal regions apart and has no posterior medial node, gave HAMD-17 $\rho$ = 0.28 (template-rebuilding interval [$-$0.27, 0.60], n = 18); the control-network pattern gave $\rho$ = 0.47 ([$-$0.10, 0.85], n = 15, nominal p = 0.09; 0.26 [$-$0.24, 0.72] with the three regions available in all 19 patients), the dorsal attention pattern 0.23 ([$-$0.44, 0.72], n = 14) and the somatomotor pattern $-$0.30 ([$-$0.67, 0.21], n = 19); none was significant after correction (maximum-statistic p $\geq$ 0.33). That the default-network regions alone gave a weaker association than the primary measure is consistent with Figure~\ref{fig:3}B, where the mPFC--dPPC and mPFC--IPL edges carried the association. This exploratory comparison does not establish specificity: the other networks are covered with fewer channels and regions, and their intervals are wide and overlap with that of the primary measure.

\paragraph{Stimulation intensity.}
Within participants, current fell with frequency in 32 of 37 participants (median Spearman $\rho$ = $-$0.40; one participant had a constant current of 5 mA in all four blocks, so no correlation could be computed), whereas charge per second rose with frequency in all. The change in distance from baseline was not related to either within participants (MDD: current r = $-$0.01 [$-$0.26, 0.19], charge per second $-$0.05 [$-$0.31, 0.20]; HC: 0.27 [$-$0.16, 0.56] and 0.10 [$-$0.09, 0.24]). The candidate frequency was the block with the highest current in 6 of 19 MDD participants and with the lowest in 4 (about 6 expected by chance for each). Calibrated currents were somewhat lower in MDD than in HC at every frequency (median differences $-$0.1 to $-$0.6 mA), with intervals including zero (nominal p 0.21--0.33). These exploratory checks did not detect a clear association with calibrated intensity; they do not separate intensity from frequency.

\paragraph{Baseline FC-pattern geometry.}
The MDS representation gives a low-dimensional view of baseline DMN FC-pattern organization relative to the HC template (Supplementary Fig.~\ref{fig:S7}A). The participants with the lowest and the highest original-space distance are highlighted, and their baseline connectivity matrices are shown alongside the HC template (Supplementary Fig.~\ref{fig:S7}B). The examples were selected from the six-edge distance distribution and are descriptive only.

\paragraph{Candidate frequency versus sham.}
The candidate frequency was closer to the HC template compared to the sham block in 15 of 19 MDD participants (78.9\%; Figure~\ref{fig:5}A--B). The conventional paired comparison favored the candidate frequency (two-sided Wilcoxon signed-rank p = 0.007), but this test does not account for selecting the minimum of four active conditions. The observed median advantage of the candidate frequency over sham was 0.050; under the best-of-four selection-adjusted null the median expectation was of the same size and the observed advantage was not significant (selection-adjusted p = 0.81; Figure~\ref{fig:5}C). The apparent retrospective advantage of the candidate frequency over the sham block was therefore not greater than expected from best-of-four selection alone.

\paragraph{Split-half analysis.}
On the second half, the candidate frequency selected on the first half was 0.05 closer to the template than the median of the four conditions in MDD and 0.02 closer in HC. Compared with sham, it was closer to the template in 11 of 19 MDD participants, with a median advantage of 0.03 versus $-$0.01 for a randomly chosen active frequency (p = 0.011); in the controls, the advantage (0.01) did not exceed that of a random frequency (p = 0.22). This comparison tests the selection against a random choice, not superiority to sham. Compared with baseline, the advantage in MDD was 0.03 versus $-$0.04 (p = 0.060). The baseline distance was reliable across halves ($\rho$ = 0.82 in MDD and 0.85 in HC).

Leaving 20, 40 or 60 s out between the halves changed the consistency of the candidate frequency little: the two halves selected the same candidate frequency in 12, 11 and 11 of 19 MDD participants (binomial p $<$ 0.001, p = 0.002 and p = 0.002) and in 8, 7 and 7 of 19 controls (p = 0.08, 0.17 and 0.17), and the rank agreement was unchanged. The advantage over sham on the second half, compared with a random frequency, was less stable (MDD: p = 0.013, 0.081 and 0.079; HC: p = 0.021, 0.086 and 0.119). The autocorrelation of the node time courses was small at these lags (median 0.08 at 20 s and 0.00 at 40 and 60 s).

\paragraph{End-of-session change in both groups.}
From baseline to the final rest, the distance from the fixed HC reference increased on average in both groups (mean change +0.02 in HC and +0.06 in MDD; Supplementary Fig.~\ref{fig:S4}). The between-group contrast was +0.04 with a 95\% bootstrap interval of [$-$0.14, +0.21], so the data do not show a difference between the groups\textquotesingle{} end-of-session changes; the interval is wide and a null contrast does not establish that the responses were equivalent. The estimate was unchanged with matched-size references and with the cosine distance (+0.04 and +0.05). The last active frequency was imbalanced between the groups and the interval between the last active block and the final rest was short (median 55 s in HC and 47 s in MDD); neither was tested.

\begin{figure}[t]
\centering
\includegraphics[width=\textwidth]{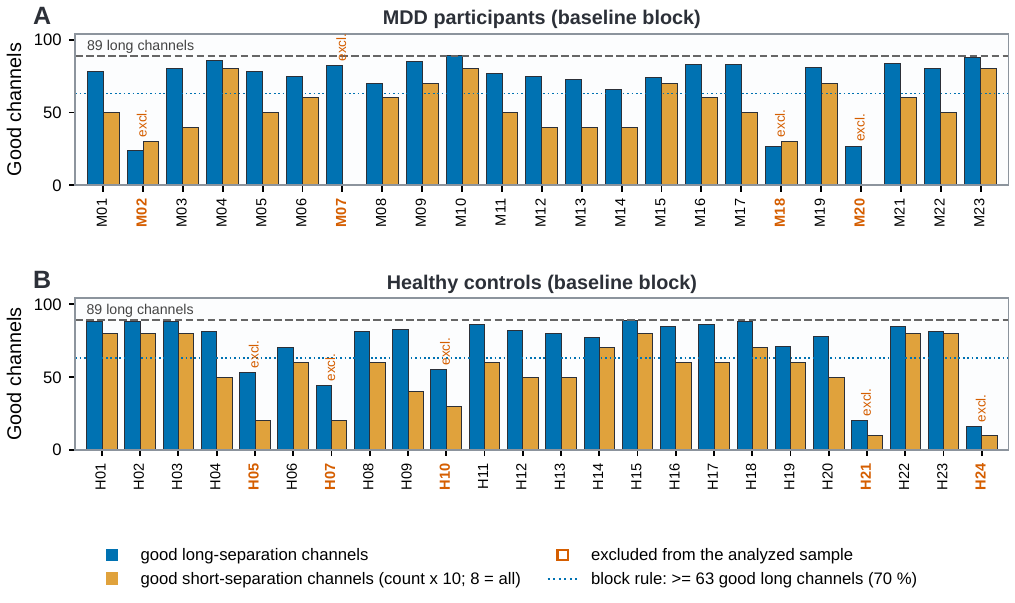}
\caption{\textbf{fNIRS data quality and participant exclusion.} Number of good long-separation channels (blue; of 89) and good short-separation channels (orange; count $\times$ 10, of 8) in the baseline block for MDD participants (A) and healthy controls (B) under the quality criteria of Section~\ref{sec:fnirs-data-preprocessing} (SCI $\geq$ 0.7, PSP $\geq$ 0.1, at least 60\% good windows). The dashed line marks the 89 long channels and the dotted line the block rule of at least 63 good long channels. Participants with orange labels did not enter the analyzed sample: M02, M18, M20, H05, H07, H10, H21 and H24 failed the coverage criteria in at least one block, and M07 had no usable short-separation channel in several blocks.}
\label{fig:S1}
\end{figure}

\begin{figure}[t]
\centering
\includegraphics[width=\textwidth]{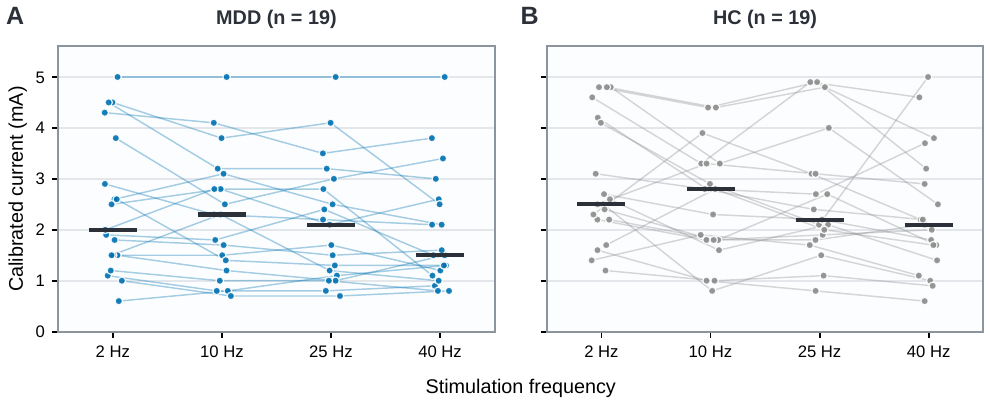}
\caption{\textbf{Individually calibrated taVNS current amplitude per stimulation frequency.} Calibrated current of every analyzed participant at each active frequency (MDD n = 19, HC n = 19); lines connect the four blocks of one participant and the horizontal bars mark the group medians. Current was calibrated before each block to a strong but non-painful percept (dashed line: 5 mA, the highest calibrated current; one MDD participant was at 5 mA in all four blocks and one control in one block). Across participants the amplitude decreased with stimulation frequency (Friedman $\chi^2$ = 26.0, p $<$ 0.001). The groups did not differ at any frequency (two-sided Mann--Whitney U tests, p = 0.21--0.33; mean $\pm$ SD in mA, MDD versus HC: 2 Hz 2.46 $\pm$ 1.35 versus 2.93 $\pm$ 1.23; 10 Hz 2.25 $\pm$ 1.22 versus 2.52 $\pm$ 1.10; 25 Hz 2.16 $\pm$ 1.20 versus 2.62 $\pm$ 1.24; 40 Hz 1.97 $\pm$ 1.15 versus 2.34 $\pm$ 1.24).}
\label{fig:S2}
\end{figure}

\begin{figure}[t]
\centering
\includegraphics[width=\textwidth]{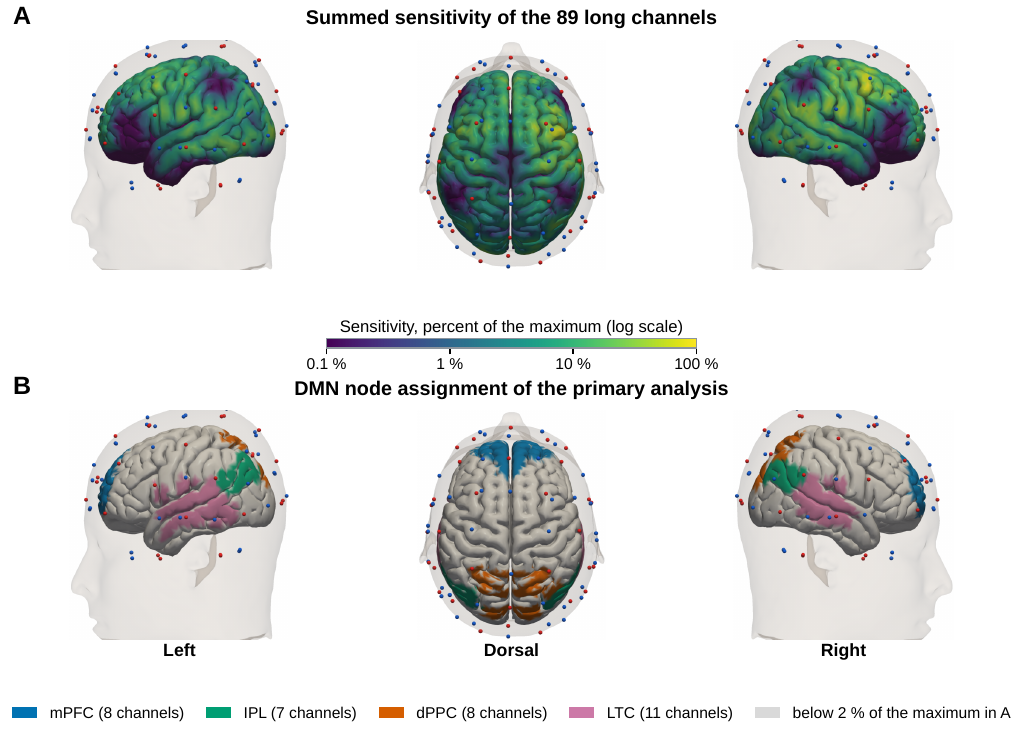}
\caption{\textbf{Forward-model sensitivity of the montage on the cortex and the DMN node assignment.} (A) Absolute sensitivity at 760 nm summed over the 89 long-separation channels on the ICBM152 pial surface of the forward model (Monte Carlo photon transport, $10^{8}$ photons per optode), shown on a logarithmic color scale as percent of its maximum (0.1\% to 100\%); vertices below 0.1\% of the maximum take the lowest color. The logarithmic scale is used because sensitivity decays roughly exponentially with depth and with distance from the optodes, so that on a linear scale only the hotspots directly beneath the optode pairs would be visible. Sources red, detectors blue, scalp translucent. (B) The four DMN nodes of the primary analysis. For every vertex, the sensitivities of the channels assigned to each node were summed; the vertex is colored by the node with the largest sum wherever that sum exceeds 2\% of the maximum sensitivity in (A), and gray where no node reaches this threshold. The colored areas therefore show the cortex to which the channels of each node are sensitive, not anatomical boundaries. The numbers in the legend are the channels assigned to each node (long channels with a weight of at least 1\%): mPFC 8, IPL 7, dPPC 8, LTC 11. Views as in Fig.~\ref{fig:1}B: left lateral, dorsal, right lateral. mPFC, medial prefrontal cortex; IPL, inferior parietal lobule; dPPC, dorsal posterior parietal cortex; LTC, lateral temporal cortex.}
\label{fig:S3}
\end{figure}

\begin{figure}[t]
\centering
\includegraphics[width=\textwidth]{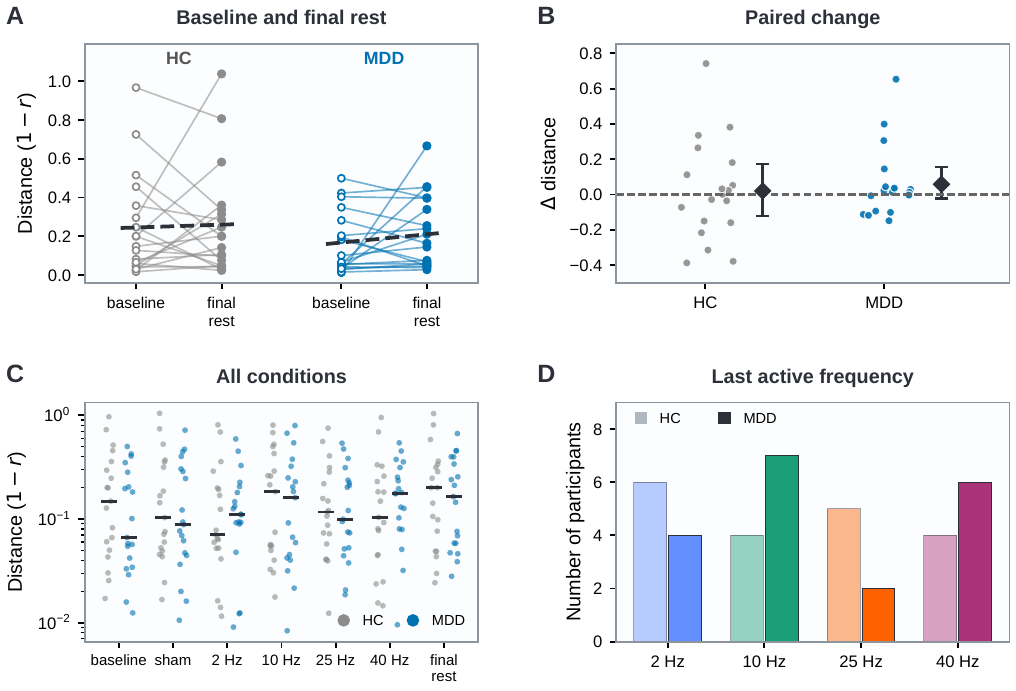}
\caption{\textbf{End-of-session change after mixed-frequency stimulation in both groups.} (A) FC-pattern distance from a fixed HC reference (correlation distance, 1 $-$ r) at baseline (open circles) and at the final rest (filled circles) for every control (gray) and MDD participant (blue); controls are assessed against the mean pattern of the other 18 controls, MDD participants against the full 19-control template; dashed lines connect the group means. (B) Paired change (final rest minus baseline) per participant, with group means (diamonds) and 95\% bootstrap intervals; the between-group contrast (MDD minus HC) was +0.04 (95\% interval [$-$0.14, 0.21]; 10,000 group-stratified participant resamples in which the references are rebuilt). Negative values indicate movement toward the HC reference pattern and nothing more. (C) Distances of both groups in all seven conditions against the same fixed references, on a logarithmic scale, with group medians as bars; active frequencies were given in randomized order and are shown as categories. (D) Last active frequency before the final rest (pale bars, HC; dark bars, MDD). The interval between the end of the last active block and the start of the final rest (trimmed analysis windows) was 55 s in HC (median; range 38--106 s) and 47 s in MDD (29--82 s); both were recorded but not tested.}
\label{fig:S4}
\end{figure}

\begin{figure}[t]
\centering
\includegraphics[width=\textwidth]{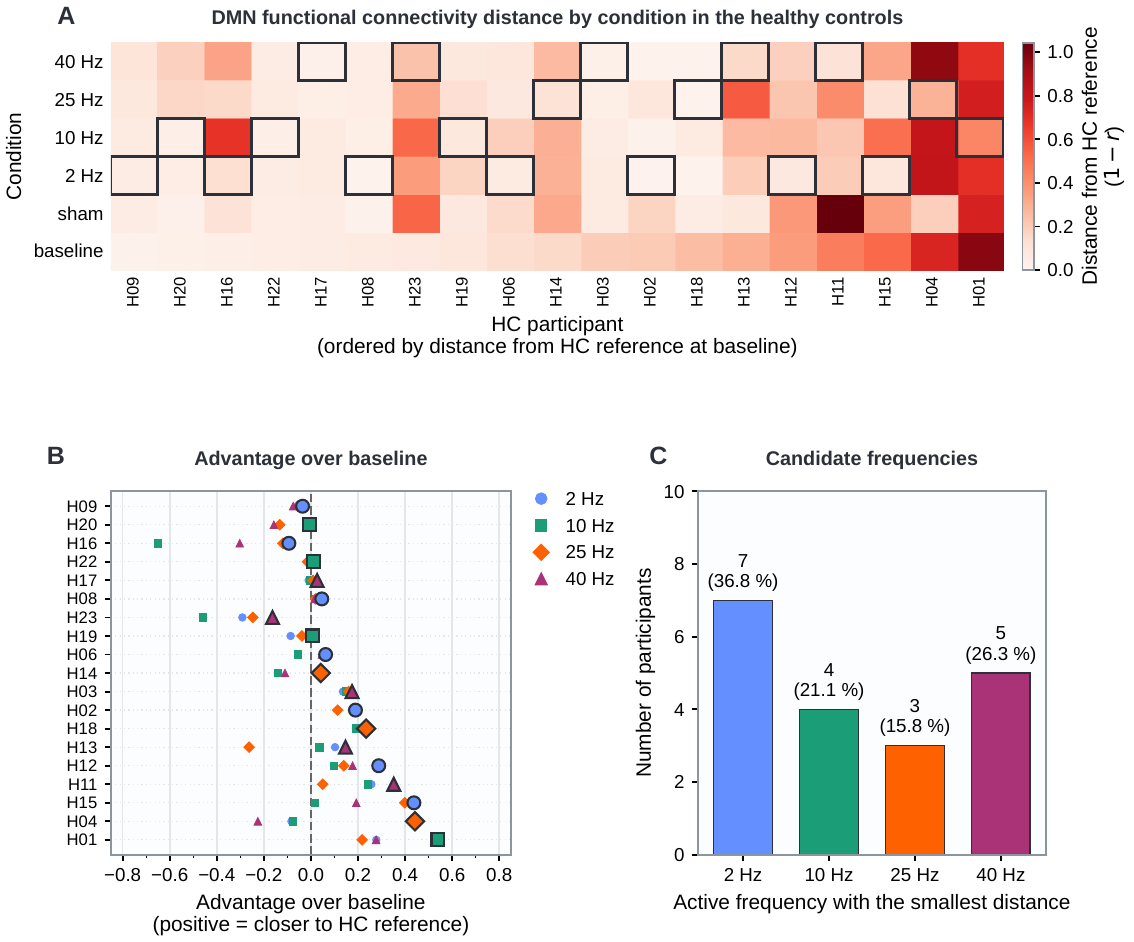}
\caption{\textbf{DMN FC-pattern distance by condition and candidate frequencies in the healthy controls.} Same layout as Figure~\ref{fig:4} for the 19 healthy controls, each assessed against the mean baseline pattern of the other 18 controls (leave-one-out reference), so that no control is compared with a reference that contains its own data. (A) Distance from the reference (correlation distance, 1 $-$ r) for every control (columns, ordered by baseline distance) and condition (rows from the bottom: baseline and sham, in session order, then 2, 10, 25 and 40 Hz, whose order was randomized); redder cells are farther from the reference. Black outlines mark each control\textquotesingle s active frequency with the smallest distance. (B) Advantage over baseline (baseline minus active distance) for each active frequency (same participant order as in A); positive values indicate that the active frequency was closer to the reference, the dashed line marks no advantage, and the larger, black-outlined symbols mark the frequency with the smallest distance. (C) Number of controls for whom each frequency had the smallest distance (2 Hz 7/19, 10 Hz 4/19, 25 Hz 3/19, 40 Hz 5/19). The selection is shown for completeness; its selection-adjusted test is reported in Section~\ref{sec:results-split-half} (p = 0.57).}
\label{fig:S5}
\end{figure}

\begin{figure}[t]
\centering
\includegraphics[width=\textwidth]{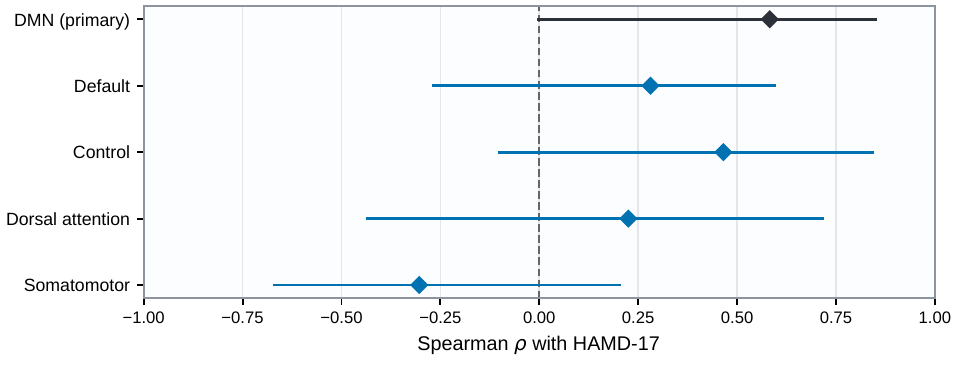}
\caption{\textbf{Within-network FC-pattern distance and symptom severity for the networks covered by the montage.} Spearman correlation with HAMD-17 of the baseline within-network pattern distance from the HC template for the primary four-node DMN measure (black) and for the region-level patterns of the default, control, dorsal attention and somatomotor networks (blue), with 95\% template-rebuilding bootstrap intervals. Regions and channel counts of each pattern, with the number of MDD participants who had every node at baseline: DMN (primary), mPFC 8, IPL 7, dPPC 8 and LTC 11 channels (n = 19); default network, IPL 6, dorsal PFC 11, medial PFC 3 and temporal 5 (n = 18); control network, lateral PFC 2, dorsolateral PFC 5, ventrolateral PFC 4 and temporal 7 (n = 15); dorsal attention network, postcentral 3, superior parietal 4 and temporo-occipital 3 (n = 14); somatomotor network, lateral 2, auditory 2 and central 4 (n = 19). The visual and salience/ventral attention networks are covered at one region each and have no within-network edge. None of the four non-primary patterns survives the maximum-statistic correction of the exploratory family.}
\label{fig:S6}
\end{figure}

\begin{figure}[t]
\centering
\includegraphics[width=\textwidth]{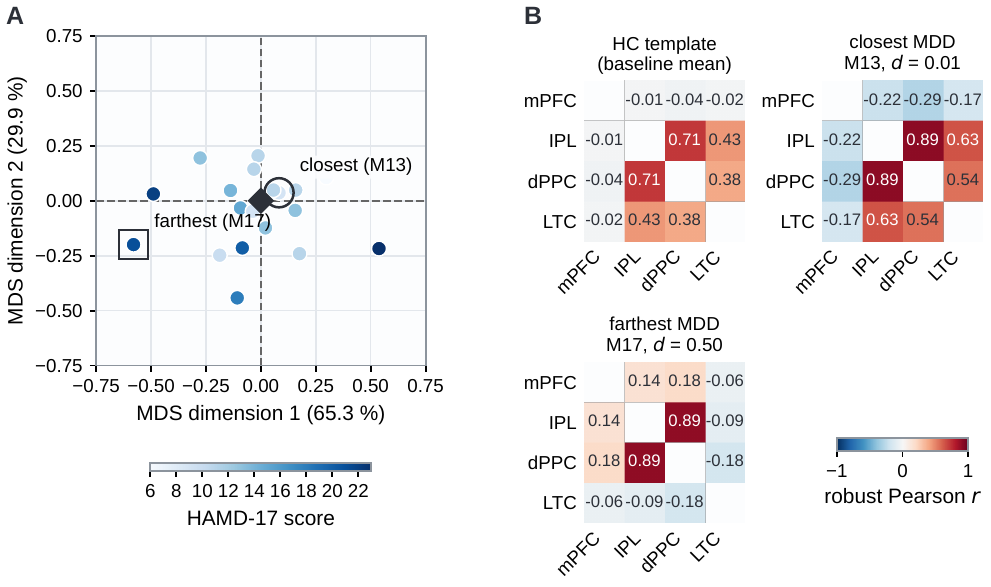}
\caption{\textbf{Baseline DMN FC-pattern geometry and representative connectivity matrices.} (A) Classical multidimensional scaling (MDS) of pairwise FC-pattern correlation distances (1 $-$ Pearson r) among all MDD participants at baseline and the HC baseline template. The configuration is shifted so that the HC template lies at the origin, marked by the black diamond at the crossing of the dashed lines; the distance of each point from the diamond therefore approximates that participant\textquotesingle s correlation distance from the template. Each point is an MDD participant colored by HAMD-17 score; the participant with the lowest original-space distance (circled) and the one with the highest distance (square) are highlighted. Dimensions 1 and 2 account for 65.3\% and 29.9\% of the positive-eigenvalue variance. The representation is descriptive only. (B) Baseline 4 $\times$ 4 functional-connectivity matrices of the HC template, the closest and the farthest MDD participant, on a common color scale; diagonals are not analyzed. Because the primary distance is correlation based, similarity reflects the relative pattern across edges rather than absolute connectivity magnitude. mPFC, medial prefrontal cortex; IPL, inferior parietal lobule; dPPC, dorsal posterior parietal cortex; LTC, lateral temporal cortex.}
\label{fig:S7}
\end{figure}

\fi

\end{document}